\documentclass[aps,prd,eqsecnum,nofootinbib,superscriptaddress]{revtex4}

\usepackage{amsmath,amsfonts,amssymb,latexsym,theorem,mathrsfs,color,tikz,
graphicx,hyperref
}
\usepackage{placeins}
\usepackage{float}

\definecolor{ink}{HTML}{162D44}
\definecolor{sea}{HTML}{00685F}
\definecolor{warm}{HTML}{A13E20}
\definecolor{cool}{HTML}{335D92}
\definecolor{muted}{HTML}{425568}

\newcommand{\ma}[1]{\mbox{$\mathcal{#1}$}}
\newcommand{\mas}[1]{\mbox{$\mathscr{#1}$}}

\newcommand{\D}{{\rm d}}

\newcommand{\ti}{\tilde}
\newcommand{\we}{\wedge}

\newtheorem{theorem}{Theorem}

\definecolor{miyamotocolor}{rgb}{0,0,0}
\definecolor{miyamotocolor}{rgb}{0.44,0.19,0.63}

\begin{document}

\title{
Wormrings in five dimensions
}


\author{Masato Nozawa}
\email{masato.nozawa@oit.ac.jp}
\affiliation{Department of General Education, Faculty of Engineering, 
Osaka Institute of Technology, 5-16-1, Omiya, Asahi-ku, 
Osaka, Osaka 535-8585, Japan}

\author{Umpei Miyamoto}
\email{umpei@akita-pu.ac.jp}
\affiliation{Research and Education Center for Comprehensive Science, Akita Prefectural University, 
84-4 Tsuchiya Ebinokuchi, Yurihonjo, Akita 015-0055, Japan}

\author{Takashi Torii}
\email{takashi.torii@oit.ac.jp}
\affiliation{Department of System Design, Osaka Institute of Technology, Osaka City, Osaka 530-8568, Japan}

\date{December 16, 2026}

\begin{abstract}
The Einstein-phantom-scalar equations in five dimensions are shown to admit a family of exact solutions describing
static, asymptotically flat wormholes with biaxial symmetry. For a certain range of parameters, these solutions possess a throat of topology $S^1\times S^2$, and are aptly dubbed ``wormrings.''  The spacetime is horizonless, geodesically complete, 
and free of curvature and conical singularities. In the thin ring limit, the wormring reduces to a static and uniform wormstring with vanishing ADM tension. Wormrings exhibit continuous nonuniqueness at fixed ADM masses and scalar charges at both ends.
A numerical analysis of stable minimal hypersurfaces reveals that throats of topology $S^3$ also arise and that four throats, two of each topology, can coexist in a single spacetime.  We further establish a sharp inequality relating the asymptotic scalar-field values to the relative redshift between the two ends of regular static wormholes in arbitrary dimensions. The bound is saturated exclusively by the Ellis-Bronnikov family, whereas the wormring exceeds it by a universal factor of $2/\sqrt{3}$, thereby evading the hypotheses
of the uniqueness theorem. This inequality translates into a lower bound on the geodesic proper time in the scalar target
space, closely related to the imaginary distance bound for Euclidean wormholes.
\end{abstract}

\maketitle


\section{Introduction}

The topological censorship theorem~\cite{Friedman:1993ty} places stringent restrictions on the spacetime topology accessible to distant observers. In a globally hyperbolic, asymptotically flat spacetime satisfying the (averaged) null energy condition, a major consequence of this theorem is that the domain of outer communications is simply connected~\cite{Galloway,Galloway:1999bp}. In four spacetime dimensions, this result implies, under suitable regularity assumptions, that each connected component of a stationary horizon cross section is a two-sphere~\cite{Chrusciel:1994tr}. This restriction serves as a key cornerstone in black hole uniqueness theorems.  In five dimensions, simple connectedness of the domain of outer communications allows for a much richer variety of horizon topologies. 
The clearest illustration is the vacuum black ring of horizon topology $S^1\times S^2$~\cite{Emparan:2001wn}. Over a range of masses and angular momenta, thin and fat black rings coexist with a Myers-Perry black hole~\cite{Myers:1986un} of horizon topology $S^3$ carrying the same conserved charges. This threefold degeneracy constitutes a discrete violation of black hole uniqueness.

Topological censorship also precludes causal communication between distinct asymptotically flat ends~\cite{Chrusciel:2009ibn}.  A traversable wormhole connecting two such ends must therefore violate the null energy condition~\cite{Morris:1988tu}. An economical classical source of this violation is provided by a single massless scalar field with a reversed-sign kinetic term, commonly referred to as a phantom scalar. In this theory, the first explicit example of a spherically symmetric traversable wormhole was constructed by Ellis~\cite{Ellis:1973yv} and Bronnikov~\cite{Bronnikov:1973fh}. 
Even in the presence of a phantom scalar, the static field equations retain a remarkable degree of rigidity. In four dimensions, Yazadjiev~\cite{Yazadjiev:2017twg} proved that every regular, static wormhole with two asymptotically flat ends belongs to the Ellis-Bronnikov family, provided that its asymptotic data satisfy a certain bound. This naturally raises the question of whether this bound is essential for uniqueness or merely a technical artifact of the proof.  

In this paper, we show that the corresponding bound
in five dimensions cannot simply be  dropped. 
We construct a three-parameter family of exact,
regular, static, nonspherical wormholes with $\mathrm{U}(1)^2$ symmetry and two asymptotically flat ends.
Drawing on the analogy with black rings, 
Dzhunushaliev et al.~\cite{Dzhunushaliev:2013jja} envisaged ringlike throats in higher-dimensional rotating wormholes. 
Here we find that, for a certain range of parameters, a throat of topology $S^1\times S^2$ is realized even
in a static spacetime. Accordingly, we refer to these solutions as ``wormrings.''

The term ``ring wormhole'' has been used in several distinct senses in the literature.
In four dimensions, it often refers to a geometry in which two spacetime regions are joined across a disk bounded by a singular ring~\cite{Clement:1998yt,Gibbons:2016bok,Gibbons:2017jzk,Frolov:2023res}.
In other models, the throat itself is a two-torus~\cite{Gonzalez-Diaz:1996iea}. 
Toroidal throats have been constructed using the thin-shell formalism~\cite{Dzhunushaliev:2019qze}, and the energy conditions at
such throats have also been studied~\cite{Dzhunushaliev:2019hfl}.

In five dimensions, one can obtain a throat of topology $S^1\times S^2$ simply by taking the direct product of a four-dimensional Ellis-Bronnikov wormhole with a circle~\cite{Dzhunushaliev:2013iia}. 
The circle then retains a finite circumference at both ends, giving rise to Kaluza-Klein asymptotics.
By contrast, both ends of our solutions are asymptotically flat in five dimensions, and the $S^1$ factor of a ringlike throat is contractible in the ambient spatial manifold.

Our construction parallels that of the original black ring.
Starting from the four-dimensional wormhole C-metric~\cite{Nozawa:2023aep}, we introduce a second scalar field via an $\mathrm{O}(1,1)$ boost in the scalar target space,  lift the solution to five dimensions and perform a double Wick rotation. A constant-time slice is diffeomorphic to $(S^2\times S^2)\setminus\{p_+,p_-\}$, where the two punctures $p_\pm$ represent the asymptotically flat ends. It is therefore simply connected and supports two independent two-cycles. In contrast, 
the corresponding slice of the five-dimensional Ellis-Bronnikov wormhole is diffeomorphic to $\mathbb R\times S^3$ and has trivial
second homology. 
The solution is horizonless, geodesically complete and free of curvature and conical singularities. 
In the large $S^1$-radius limit, the geometry approaches a tensionless, uniform wormstring whose four-dimensional Einstein-frame metric reduces to the Ellis-Bronnikov wormhole.

The relative thickness of a wormring remains a free parameter even when the Arnowitt-Deser-Misner (ADM)
masses and scalar charges are specified at both ends. This continuous nonuniqueness is reminiscent of the property 
exhibited by dipole black rings~\cite{Emparan:2004wy}. 
Furthermore, a five-dimensional Ellis-Bronnikov wormhole can also have the same ADM mass and scalar charge at one chosen end.

The two families can be distinguished by a dimensionless quantity $\ma D$ (\ref{rigidityD}) that combines the difference in the
asymptotic scalar values with the relative redshift  between the two ends.
In $n\geq 4$ dimensions, the additional hypothesis in the uniqueness theorem takes the form $0<\ma D\leq\pi$.
We prove that every regular static wormhole with two asymptotically flat ends in this theory satisfies the sharp lower bound $\ma D\geq\pi$, with equality if and only if it belongs to the Ellis-Bronnikov family. 
By contrast, the wormring family attains the parameter-independent value $\ma D=2\pi/\sqrt{3}$. 
Geometrically, $\ma D$ measures the normalized proper time along a geodesic in the scalar target space.

Despite having a fixed ambient spatial topology, a single wormring geometry can harbor throats of distinct topologies. 
We identify throats with compact, connected, stable minimal hypersurfaces that separate the two ends
on a constant-time slice. For suitable parameter values, we find numerically that four stable throats coexist, two of topology
$S^1\times S^2$ and two of topology $S^3$. Among the branches explored here, the topology of 
the least-area throat can change as the ring thickness varies, even when the ADM masses and scalar charges at both ends are held fixed.

The remainder of this paper is organized as follows.
In section~\ref{sec:wormhole}, we review the arbitrary-dimensional Ellis-Bronnikov wormhole, and derive a sharp inequality relating the asymptotic values of the scalar field to the relative redshift between the two ends of a regular static wormhole. 
In section~\ref{sec:ring}, we construct the wormring solution, and examine various properties of the solution. 
In section~\ref{sec:throats}, we determine the location, topology, and variational stability of the throats. 
Concluding remarks and future directions are presented in section~\ref{sec:conclusion}. 
Appendix~\ref{sec:uniqueness} gives a new proof of the  uniqueness
theorem for static wormholes in arbitrary dimensions, and provides a geometric interpretation of the bound. 
Various coordinate systems are summarized in appendix~\ref{sec:coordinates}. 
Appendix~\ref{app:EGlimit} examines two limits of the wormring solution that 
yield a family of Ellis-Gibbons solutions.


\section{Static wormholes}
\label{sec:wormhole}

We consider Einstein gravity coupled to a massless phantom scalar field $\phi$ in $n\geq 4$ spacetime
dimensions. The Lagrangian is 
\begin{align}
\label{Lag}
\ma L_n =R +\frac 12 (\nabla\phi)^2 \,. 
\end{align}
Here, $R$ denotes the $n$-dimensional scalar curvature.  
The kinetic term of a scalar field has the  opposite sign  to that of the  normal scalar field. 
The scalar  potential is taken to vanish identically.\footnote{
Balanced static black rings in five dimensions supported by a self-interacting phantom scalar 
were constructed numerically in~\cite{Kleihaus:2019wck}. For the wormrings considered here, the presence
of two asymptotically flat ends permits us to dispense with the scalar potential.
}
The Einstein equations and the scalar field equation read
\begin{align}
\label{}
R_{\mu\nu}=-\frac 12 \nabla_\mu \phi \nabla_\nu \phi \,, \qquad 
\nabla^2 \phi=0 \,.  
\end{align}

We restrict attention to static solutions for which 
the metric and the scalar field are invariant under the time translation and reflection.
We therefore write
\begin{align}
\label{staticmetric}
\D s^2=-V^2 \D t^2+g_{ij}\D x^i \D x^j=
-V^2 \D t^2+V^{-\frac{2}{n-3}} h_{ij}\D x^i \D x^j \,, \qquad \phi=\phi(x^i) \,,
\end{align}
where $V>0$ is the square-root of the norm of the static Killing vector, 
$g_{ij}$ denotes the induced metric on the constant time slice $\Sigma$, and $h_{ij}$ is
the $(n-1)$-dimensional Einstein-frame metric obtained by dimensional reduction along the static Killing field.

We are interested in asymptotically flat wormholes and wormrings in the following sections,  for which 
we can introduce, at each end,  asymptotically Cartesian coordinates $x^i$ for the Einstein-frame
metric $h_{ij}$ and define $r=(\delta_{ij}x^ix^j)^{1/2}$. 
We therefore impose the following boundary conditions as $r\to\infty$ at either end
\begin{align}
\label{BCn}
V=V_\pm \left(1-\frac{m_\pm }{r^{n-3}}\right)+O(1/r^{n-2}) \,, \qquad 
\phi=\phi_\pm +\frac{q_\pm }{r^{n-3}}+O(1/r^{n-2})\,, \qquad 
h_{ij}=\delta_{ij}+O(1/r^{n-2})\,,
\end{align}
where $V_\pm$ and $\phi_\pm$ are the asymptotic values of the lapse function and the 
scalar field, respectively. Here and  in what follows,  the subscript $\pm$ distinguishes quantities for each end. 
$m_\pm$ and $q_\pm$ are constants related to the ADM masses and the scalar charges. 
To compute these quantities, we need  to normalize the timelike Killing field at each end ($\xi_\pm \cdot \xi_\pm\to -1$) as 
\begin{align}
\label{}
\xi_+=V_+^{-1}\frac{\partial}{\partial t} \,,\qquad \xi_-=V_-^{-1} \frac{\partial}{\partial t}  \,,
\end{align}
With this normalization,  
the ADM mass (Komar charge) and the scalar charge are defined by 
\begin{align}
\label{}
M_\pm =- \frac{n-2}{16\pi (n-3) G_n} \int _{S_\pm ^{n-2}}  \star \D \xi_\pm \,, \qquad 
Q_\pm =-\frac{n-2}{8\pi (n-3) G_n}\int _{S_\pm ^{n-2}} \star (\xi _\pm \we \D \phi ) \,,
\end{align}
where $G_n$ is the $n$-dimensional gravitational constant. 
We therefore have 
\begin{align}
\label{}
M_\pm =\frac{(n-2)\Omega_{n-2}}{8\pi G_n V_\pm }m_\pm \,, \qquad 
Q_\pm =\frac{(n-2)\Omega_{n-2}}{8\pi G_n V_\pm }q_\pm \,. 
\end{align}
Here, $\Omega_{n-2}$ denotes the area of the unit $(n-2)$-sphere.

\subsection{Ellis-Bronnikov wormhole}

The first exact solution of Einstein's equations describing a traversable wormhole was obtained
independently by Ellis~\cite{Ellis:1973yv} and Bronnikov~\cite{Bronnikov:1973fh} in 1973. 
This four-dimensional solution has since served as the prototype for static, spherically symmetric traversable wormholes.
The higher-dimensional generalization was first given by \cite{Torii:2013xba} for the vanishing ADM mass case, and later generalized by \cite{Dzhunushaliev:2013jja} into the massive case. 
Following  the notation in \cite{Martinez:2020hjm}, 
the $n(\ge 4)$-dimensional Ellis-Bronnikov wormhole solution reads
\begin{subequations}
\label{EB}
\begin{align}
\D s^2=&\,-e^{-2\beta u}\D t^2+\frac{m^{\frac{2}{n-3}}e^{\frac{2\beta }{n-3}u}}{(\sin u)^{\frac{2}{n-3}} }\left[
\frac{\D u^2}{(n-3)^2\sin^2 u}+\D \Omega_{n-2}^2
\right]\,, \\
\phi=&\, \pm \sqrt{\frac{2(n-2)(1+\beta^2)}{n-3}} \, u \,,
\label{EBscalar}
\end{align}
\end{subequations}
where $\D \Omega_{n-2}^2$ is the metric of a unit round $(n-2)$-sphere. 
The solution is specified by two parameters $m>0$ and $\beta\in \mathbb R$, 
which are combined to represent the ADM mass and the scalar charge. 
The level sets of the radial coordinate $u$ ($0<u<\pi$) coincide with those of the scalar field. 
In what follows, we employ the upper sign in (\ref{EBscalar}), since the lower sign 
simply represents the reflection of the scalar field. 
To make the asymptotic flatness manifest, 
we change the coordinate $u= U_{\rm EB}(\chi )$, where 
\begin{align}
\label{}
 U_{\rm EB}(\chi )\equiv\frac {\pi}{2} -\arctan \left(\frac \chi m\right)\,. 
\end{align} 
This gives 
\begin{align}
\label{EB2}
\D s^2=&\,-e^{-2\beta U_{\rm EB}(\chi)} \D t^2+e^{\frac{2\beta}{n-3} U_{\rm EB}(\chi)}
(\chi^2+m^2)^{\frac{1}{n-3}}
\left[\frac{\D \chi^2}{(n-3)^2(\chi^2+m^2)}
+\D \Omega_{n-2}^2 
\right]\,,
\end{align}

The spacetime is static, spherically symmetric, and 
asymptotically flat at both ends $\chi\to \pm \infty$ with 
the corresponding ADM masses 
\begin{align}
\label{EB_ADMmass}
M_+=\frac{(n-2)\Omega_{n-2}}{8\pi G_n} \beta m \,, \qquad 
M_-=-\frac{(n-2)\Omega_{n-2}}{8\pi G_n} e^{\beta \pi }\beta  m\,.
\end{align}
Since $U_{\rm EB}\to 0 $ for $\chi\to \infty$ and $U_{\rm EB}\to \pi $ for $\chi\to -\infty$, 
this accounts for the factor $e^{\beta \pi }$ in $M_-$ of (\ref{EB_ADMmass}). 
The scalar charges are given by 
\begin{align}
\label{}
Q_+ = \frac{(n-2)\Omega_{n-2} m}{8\pi G_n}\sqrt{\frac{2(n-2)(1+\beta^2)}{n-3}} \,, \qquad 
Q_-=- \frac{(n-2)\Omega_{n-2} me^{\pi \beta} }{8\pi G_n}\sqrt{\frac{2(n-2)(1+\beta^2)}{n-3}}  \,. 
\end{align}
In particular, the squared mass-to-charge ratio is the same at both ends (see \ref{uniqueness:bsol})
\begin{align}
\label{}
\frac{M_+^2}{Q_+^2}=\frac{M_-^2}{Q_-^2}=\frac{(n-3)\beta^2}{2(n-2)(1+\beta^2)}<\frac{n-3}{2(n-2)} \,. 
\end{align}
The case $\beta=0$ is ultrastatic and has vanishing ADM mass at both ends.

Because $e^{-2\beta U_{\rm EB}(\chi)}$ is strictly positive, the spacetime contains no Killing horizon.
Moreover, it is geodesically complete and free of curvature singularities. 
These properties are the fundamental geometric requirements for a regular traversable wormhole.
The areal radius $(\chi^2+m^2)^{\frac{1}{2(n-3)}} e^{\frac{\beta}{n-3} U_{\rm EB}}$ attains a unique minimum at 
 \begin{align}
\label{}
\chi=m \beta \,,
\end{align}
at which the corresponding $S^{n-2}$ orbit constitutes the wormhole throat.
Since the $S^{n-2}$ orbits are nondegenerate throughout the entire range
$\chi\in(-\infty,\infty)$, the spatial hypersurface  
has the splitting $\Sigma \simeq \mathbb R\times S^{n-2}$  and 
hence deformation retracts onto the throat. 
Therefore the second integral homology group  is trivial for $n\ge 5$
\begin{align}
\label{H2EG}
H_2 (\Sigma; \mathbb Z)\simeq H_2 (S^{n-2}; \mathbb Z)=0 \,. 
\end{align}

The Ellis-Bronnikov solution has been extended in several directions: charged solutions \cite{Huang:2019arj,Nozawa:2020wet}, asymptotically anti-de Sitter solutions \cite{Huang:2020qmn,Nozawa:2020gzz,Blazquez-Salcedo:2020nsa}. In $n=4$ dimensions, 
further extensions to the C-metric \cite{Nozawa:2023aep}, the Robinson-Trautman solution
\cite{Tahamtan:2016fur,Nozawa:2023boa} and the NUT-charged solution \cite{Nozawa:2026jls} are possible. 
In five dimensions, the integrability of the Toda
system has recently led to exact rotating wormhole
solutions of cohomogeneity one
~\cite{Nozawa:2026wfl,Blazquez-Salcedo:2026wbi}.

\subsection{Rigidity inequality for static wormholes}

Let us now take a closer look at the asymptotic data of the Ellis-Bronnikov wormhole (\ref{EB}).
Since $u$ ranges from $0$ to $\pi$, equation (\ref{EB}) gives
\begin{align}
\ln\frac{V_-}{V_+}=-\pi\beta \,, \qquad
\sqrt{\frac{n-3}{2(n-2)}}\,|\phi_--\phi_+|
=\pi\sqrt{1+\beta^2} \,.
\label{EBdata}
\end{align}
Eliminating $\beta$  prompts us to introduce the following combination of asymptotic data for a general static wormhole
\begin{align}
\label{rigidityD}
\ma D\equiv
\sqrt{\frac{n-3}{2(n-2)}(\phi_--\phi_+)^2
-\left(\ln\frac{V_-}{V_+}\right)^2} \,.
\end{align}
This quantity is invariant under a constant shift and the reflection of the
scalar field, and a constant rescaling of the time coordinate.
Its reality and strict positivity under the assumptions
stated below are established in appendix~\ref{sec:uniqueness}.
One can verify from (\ref{EBdata}) and (\ref{rigidityD}) that the Ellis-Bronnikov family satisfies
$\ma D_{\rm EB}=\pi$.

In four spacetime dimensions, Yazadjiev~\cite{Yazadjiev:2017twg} established the uniqueness
of the Ellis-Bronnikov wormhole under the condition $0<\ma D\leq\pi$. 
We extend this result to arbitrary spacetime dimensions $n\geq 4$ as follows.

\begin{theorem}
\label{th:uni}
Let $(M,g_{\mu\nu},\phi)$ be a smooth, connected, geodesically complete, static solution of the
Einstein-phantom-scalar equations in $n(\ge 4)$  spacetime dimensions. 
Suppose that the lapse is strictly positive and that a constant-time slice has no inner boundaries and
precisely two asymptotically flat ends satisfying (\ref{BCn}).
If the asymptotic data satisfy
\begin{align}
\label{uniqueness:condphi}
 0<\ma D \leq\pi\,,
\end{align}
then the spacetime belongs  to  the $n$-dimensional Ellis-Bronnikov family  (\ref{EB}).
\end{theorem}

In appendix \ref{sec:uniqueness}, we provide a new proof based on  divergence identities. 
It is worth emphasizing that the proof makes no assumptions
about the location, topology, or number of wormhole throats.

An immediate consequence of Theorem~\ref{th:uni} deserves special attention.
Since the Ellis-Bronnikov wormhole satisfies $\ma D=\pi$, 
the theorem rules out the entire interval $0<\ma D<\pi$. 
Combining this observation with the strict positivity of
$\ma D$ established independently of
(\ref{uniqueness:condphi}) in appendix~\ref{sec:uniqueness},
we arrive at the sharp inequality
\begin{align}
\label{rigidity}
\ma D\geq\pi \,,
\end{align}
with equality if and only if the spacetime is isometric
to the Ellis-Bronnikov family.
The upper bound imposed as a hypothesis of the uniqueness
theorem therefore emerges as a universal lower bound on the asymptotic data.

It follows that the possibility of nonspherical static wormholes
satisfying the strict inequality $\ma D>\pi$ remains open.
In the following section, we demonstrate that this
possibility is indeed realized in five dimensions.


\section{Wormring}
\label{sec:ring}

In this section, we first present an exact nonspherical wormhole solution that bridges 
two asymptotically flat ends in five dimensions. 
We then reveal basic physical properties of the static wormring geometry. 
We demonstrate that the spacetime is free of scalar polynomial curvature singularities.
In the appropriate limit, the solution is approximated by a string-like geometry,
whose four-dimensional Einstein-frame metric represents a four-dimensional Ellis-Bronnikov wormhole. 
The spacetime is endowed with disks, for which the $S^1$ is contractible. 
A detailed investigation of the wormhole throat is deferred to the next section.

\subsection{Wormring metric}

We now present a wormring geometry of the five-dimensional 
Einstein-phantom-scalar theory (\ref{Lag}). 
Its construction closely parallels that of the five-dimensional black ring.\footnote{
The black ring with horizon topology $S^1\times S^2$~\cite{Emparan:2001wn} can be obtained by a Kaluza-Klein uplift of the four-dimensional Einstein-Maxwell-dilatonic C-metric~\cite{Dowker:1993bt}, followed by a  double Wick rotation. Under this analytic continuation, the acceleration horizon of the C-metric turns into 
the $S^1$ axis of the ring. For the wormring, we take as our seed  the four-dimensional 
``wormhole C-metric'' of~\cite{Nozawa:2023aep}, setting $g=\beta=0$ in the notation of that reference. With this choice, a single period for the azimuthal angle makes both portions of the symmetry axis regular even at nonzero acceleration, i.e., 
there appear no conical singularities. We then introduce a second, initially trivial scalar field and apply an ${\rm O}(1,1)$ boost in the two-scalar target space. Finally, we uplift the solution to five dimensions and analytically continue both the Kaluza-Klein coordinate and the original time coordinate, yielding the solution (\ref{wormring}).}
The metric and scalar field take the form
\begin{subequations}
\label{wormring}
\begin{align}
\D s^2=&\,- e^{-2\alpha U(x,y)}\D t^2
+e^{\alpha U(x,y)} \D s_4^2 \,,
\\
\phi=&\, \sqrt{4+3\alpha^2} \, U(x,y) \,,
\end{align}
\end{subequations}
where  the four-dimensional base space metric is 
\begin{align}
\label{base}
\D s_4^2=\frac{r_0^2}{(1-x y)^2}\Bigg[
(\mu^2+y^2)\left(\frac{\D x^2}{1-x^2}+(1-x^2)\D \phi_1^2 \right)
+(1+\mu^2x^2)\left(\frac{\D y^2}{1-y^2}+(1-y^2)\D \phi_2^2\right)
\Bigg]\,.
\end{align}
Here, $U=U(x,y)$ is given by 
\begin{align}
\label{}
U(x,y)= \frac \pi 2 -\arctan(\mu x) -\arctan\left(\frac{y}{\mu }\right)\,.
\end{align}
The solution is specified by three parameters 
$r_0 (>0)$, $\mu (>0)$ and $\alpha \in \mathbb R$.  
The coordinates $x$ and $y $ range over
\begin{align}
\label{domain}
-1\le x \le 1 \,, \qquad -1 \le y\le  1 \,. 
\end{align}
The $\phi_1$-orbits shrink to zero size at $x=\pm1$, similarly the $\phi_2$-orbits close at $y=\pm1$. 
Each of the two expressions in parentheses in (\ref{base}) is the metric on a unit round two-sphere.
The loci $x=\pm1$ and $y=\pm1$ are the axes of
$\partial/\partial \phi_1$ and $\partial/\partial \phi_2$, respectively.
Since the $(x,\phi_1)$ and $(y,\phi_2)$ sectors of (\ref{base}) are each proportional to the metric of
a unit round two-sphere, regularity at both poles of each sphere fixes the periods of $\phi_1$ and
$\phi_2$ to $2\pi$. 
From a physical point of view, the repulsive effect of the phantom scalar appears to compensate the gravitational self-attraction of the ring, playing a role analogous to that of centrifugal force in preventing the collapse of a rotating vacuum black ring.

A constant-time slice is diffeomorphic to 
$(S^2\times S^2)\setminus\{p_+,p_-\}$, where 
$p_+=(1,1)$ and $p_-=(-1,-1)$ represent the two opposite corners of the 
coordinate domain in the $xy$-plane. As we show in the next subsection,
the two punctures correspond to two asymptotically flat ends. 
Removing two points from $S^2\times S^2$ leaves both the fundamental group and the second integral homology group unchanged.
Thus $\Sigma$ is simply connected and
\begin{align}
\label{H2ring}
H_2(\Sigma, \mathbb Z)\simeq H_2 (S^2 \times S^2; \mathbb Z)\simeq \mathbb Z\oplus \mathbb Z \,. 
\end{align}
Thus, the wormring (\ref{wormring})  and the $n=5$ Ellis-Bronnikov wormhole (\ref{EB}) are distinguished by the 
topology of a spatial hypersurface.  One  can also verify that the constant time-slice of the metric (\ref{wormring}) is not conformally flat unlike (\ref{EB}). This therefore gives a quick check that two geometries (\ref{EB}) and 
(\ref{wormring}) are not isometric.

For any fixed $y$ with $|y|<1$, the constant-$t,y$ surface has topology $S^1\times S^2$.
The same holds for the constant-$(t,x)$ surfaces with $|x|<1$, so topology alone does not single out either
coordinate as the ``radial'' coordinate. Indeed, the family of 
solutions~(\ref{wormring}) is invariant under the discrete transformation
\begin{align}
\label{discretesym}
\mu \to \mu^{-1} \,, \qquad r_0 \to \mu r_0 \,, \qquad 
x\leftrightarrow y\,, \qquad 
\phi_1 \leftrightarrow \phi_2 \,.  
\end{align}
This symmetry exchanges the role of two independent two cycles, 
and plays a key role in the analysis of the throat geometry in section~\ref{sec:throats}. 
In particular, at the self-dual point $\mu=1$, this discrete
transformation becomes an isometry of the spacetime.

\subsection{Asymptotics}

For $\mu>0$, the metric and the scalar field are smooth everywhere on $S^2\times S^2$ except possibly at the two points $p_\pm$, where the conformal factor $(1-xy)^{-2}$ in (\ref{base}) diverges. 
We now demonstrate that these points are indeed two asymptotic ends that the 
wormring metric interpolates. 

At one end $y=x=+1$,  introduce new coordinates $(\rho,\theta)$ by
\begin{subequations}
\label{rtheta}
\begin{align}
x=&\, 1-\frac{2r_0^2(1+\mu ^2)\cos^2\theta }{\rho^2}-\frac{r_0^4(1+\mu ^2)\cos^2\theta }{\rho^4}[1-3\mu ^2+(\mu ^2-3)\cos2\theta ]\,, 
\\
y=&\,1 -\frac{2r_0^2(1+\mu ^2)\sin^2\theta }{\rho^2}-\frac{r_0^4(1+\mu ^2)\sin^2\theta }{\rho^4}[\mu ^2-3+(3\mu ^2-1)\cos2\theta ]\,.
\end{align}
Then, the asymptotic solution $\rho \to \infty $ reads 
\end{subequations}
\begin{align}
\label{asy}
 \D s^2\simeq  -\left(1-\frac{4 \mu \alpha r_0^2 }{\rho^2}\right)\D t^2
 +\left(1+\frac{2\mu \alpha r_0^2}{\rho^2}\right)(\D \rho^2+\rho^2 \D \Omega_3^2 )\,,\qquad 
 \phi\simeq \frac{2\mu r_0^2 \sqrt{4+3\alpha^2}}{\rho^2}\,, 
\end{align}
where $\D \Omega_3^2=\D \theta ^2+\cos^2\theta \D \phi_1^2+\sin^2\theta \D \phi_2^2$ is the metric of a round three-sphere. 
Thus, the spacetime is asymptotically flat with the ADM mass and the scalar charge
\begin{align}
\label{ADM+}
M_+=\frac{3 \pi \alpha \mu r_0^2 }{2G_5}  \,, \qquad 
Q_+=\frac{3\pi}{2G_5}\mu r_0^2\sqrt{4+3\alpha^2} \,. 
\end{align}

Another asymptotic end corresponds to $x=y=-1$. 
Defining $\ti t=e^{-\pi \alpha} t$ and 
\begin{align}
\label{}
x=&\, -1+\frac{2e^{\pi \alpha}(1+\mu ^2)r_0^2\cos^2\theta}{\ti \rho^2}+
\frac{e^{2\pi \alpha}r_0^4(1+\mu ^2)\cos^2\theta }{\ti \rho^4}[1-3\mu ^2+(\mu ^2-3)\cos2\theta ]\,, 
\\
 y=&\,-1 +\frac{2e^{\pi \alpha}r_0^2(1+\mu ^2)\sin^2\theta }{\ti \rho^2}+\frac{e^{2\pi \alpha}r_0^4(1+\mu ^2)\sin^2\theta }{\ti \rho^4}[\mu ^2-3+(3\mu ^2-1)\cos2\theta ]\,, 
\end{align}
one finds the asymptotic behavior for $\ti \rho \to \infty$ as 
\begin{align}
\label{asy2}
 \D s^2\simeq&\,  -\left(1+\frac{4 e^{\pi\alpha}\mu \alpha r_0^2 }{\ti \rho^2}\right)\D \ti t\,^2
 +\left(1-\frac{2\mu e^{\pi\alpha}\alpha r_0^2}{\ti \rho^2}\right)(\D \ti \rho^2+\ti \rho^2 \D \Omega_3^2 )\,,
 \\
 \phi \simeq &\, \sqrt{4+3\alpha^2} \pi -\frac{2 e^{\pi \alpha}\sqrt{4+3\alpha^2}\mu r_0^2}{\ti \rho^2} \,. 
\end{align}
Thus 
\begin{align}
\label{ADM-}
M_-=-\frac{3 \pi\alpha e^{\pi\alpha}  \mu r_0^2 }{2G_5} \,, \qquad 
Q_-=-\frac {3\pi}{2G_5}e^{\pi\alpha} \sqrt{4+3\alpha^2}\mu r_0^2 \,. 
\end{align}
We therefore have 
\begin{align}
\label{}
\frac{M_+^2}{Q_+^2}=\frac{M_-^2}{Q_-^2}=\frac{\alpha^2}{4+3\alpha^2}<\frac 13 \,. 
\end{align}
This conforms to the general inequality between the ADM mass and the scalar charge 
in the regular static wormhole geometry, see (\ref{uniqueness:MD}) in appendix~\ref{sec:uniqueness}.

\subsection{Regularity and geodesic completeness}

The scalar curvature $R=-(\nabla \phi)^2/2$ and the Kretschmann invariant $K=R_{\mu\nu\rho\sigma}R^{\mu\nu\rho\sigma}$ for the metric (\ref{wormring}) are given by 
\begin{align}
\label{scalarcurvature}
R=&\,-\frac{(4+3\alpha^2)\mu ^2(1+\mu ^2)(1-xy)^3(1+xy)e^{-\alpha U}}{2r_0^2(1+\mu ^2x^2)^2(\mu ^2+y^2)^2} \,, 
\\
\label{}
K=&\,
\frac{\mu ^2 (1+\mu ^2)(1-x y)^4}{4r_0^4 (1+\mu ^2x^2)^4 (\mu ^2+y^2)^4 }e^{-2\alpha U} \ma K(x,y) \,,
\end{align}
where $\mathcal{K}(x,y) = \sum_{i,j=0}^4 a_{ij} x^i y^j$ is a polynomial whose coefficients $a_{ij}$ need not be given explicitly. It turns out that both curvature invariants remain finite throughout the coordinate domain~(\ref{domain}). 
Since the present spacetime satisfies $R_{\mu\nu}R^{\mu\nu}=R^2$, the Weyl invariant also remains finite. 
We therefore conclude that the spacetime is free of curvature polynomial singularities. 

We next establish geodesic completeness. Since the spatial metric $g_{ij}$ is smooth in the interior
and asymptotically flat at both ends, the Riemannian manifold $(\Sigma,g_{ij})$ is complete.
Furthermore, since $0<U<\pi$, the lapse function $V=e^{-\alpha U}$ is bounded away from zero.
In particular, the static Killing field is everywhere timelike.

Consider an affinely parametrized geodesic $x^\mu(\lambda)$ with an affine parameter $\lambda$. 
The conserved energy $E=V^2\dot t$ and the normalization
$g_{\mu\nu}\dot x^\mu\dot x^\nu=\delta $ ($\delta=0, \pm 1$) give
\begin{align}
\label{geodesic}
\dot t=\frac{E}{V^2} \,, \qquad
g_{ij}\dot x^i\dot x^j
=\delta+\frac{E^2}{V^2} \,,
\end{align}
where a dot denotes differentiation with respect to $\lambda$.
Both $\dot t$ and the spatial speed are therefore bounded. 
By completeness of the spatial metric, the geodesic and its tangent vector remain in a compact subset of the
tangent bundle over any finite interval of the affine parameter. The standard extension theorem for ordinary differential equations then guarantees that the geodesic can be extended to arbitrary values of $\lambda$~\cite{Sanchez:2005static}, 
as we desired to show.

\subsection{Continuous nonuniqueness of wormrings}
\label{sec:infinitenonuni}

A striking feature of the wormring solution is that the dimensionless parameter $\mu$ can be varied continuously
while keeping the ADM masses and scalar charges at both asymptotic ends fixed. 
Indeed, these conserved quantities depend on the parameters
$\mu$ and $r_0$ only through the combination $\mu r_0^2$, see (\ref{ADM+}) and (\ref{ADM-}).
In other words, the wormring solution realizes the continuous non-uniqueness. 

To establish that this freedom indeed corresponds geometrically to distinct solutions, we focus on the 
critical points $\D \phi =0$ of the scalar field on $\Sigma$. Due to $R=-(\nabla \phi)^2/2$ and (\ref{scalarcurvature}), 
the precisely two critical points occur in the $xy$-plane at 
\begin{align}
\label{}
q_1=(1, -1)\,, \qquad q_2 =(-1, 1) \,. 
\end{align}
These are the two remaining corners of the coordinate domain (\ref{domain}), the other two corresponding to the asymptotically flat ends. One can thus define the following dimensionless invariant
\begin{align}
\label{invariantI}
\mathcal  I \equiv \frac{|\phi(q_1)-\phi(q_2)|}{|\phi_+-\phi_-|}
=\left|1-\frac 4\pi \arctan\mu \right|\,.
\end{align}
This quantity is invariant under constant shift $\phi \to \phi+{\rm const.}$ and reflection $\phi\to -\phi $ of the massless scalar field, as well as under the discrete transformation (\ref{discretesym}).
It decreases monotonically from unity to zero as $\mu$ increases from zero to the self-dual value $\mu=1$. 
Thus, up to the discrete degeneracy $\mu\to  \mu^{-1}$, different values of $\mu$ correspond to 
geometrically distinct solutions. This establishes the continuous nonuniqueness of static wormrings at fixed asymptotic charges.
As we show in appendix~\ref{sec:toric}, the invariant  $\ma I$ also admits a geometric interpretation in terms
of the K\"ahler geometry of a conformal compactification of the base space.

The nonuniqueness extends beyond the wormring family itself.
Indeed, the  five-dimensional Ellis-Bronnikov wormhole (\ref{EB}) 
can carry precisely the same ADM mass and scalar charge as a wormring at the plus asymptotic end
by setting
\begin{align}
\label{EBringId}
m=\frac{4\mu r_0^2}{\sqrt 3}\,, \qquad \beta=\frac{\sqrt 3}{2}\alpha \,. 
\end{align}
The charges therefore agree at both ends simultaneously if and only if $\alpha=\beta=0$.

The origin of this nonuniqueness can be understood in light of Theorem~\ref{th:uni}.
For the wormring solution, the asymptotic analysis shows 
\begin{align}
\label{}
\phi_+=0\,, \qquad \phi_-=\sqrt{4+3\alpha^2}\pi \,, \qquad 
V_+=1 \,, \qquad V_-=e^{-\pi \alpha} \,.
\end{align}
In particular, varying $\mu$ at fixed $\alpha$ and $\mu r_0^2$ leaves all four of these asymptotic
values unchanged. Then, we obtain 
\begin{align}
\label{}
\ma D_{\rm ring}=\frac{2\pi}{\sqrt 3} > \pi \,. 
\end{align}
Thus, the wormring family realizes the strict inequality in (\ref{rigidity}) throughout its entire parameter space.
The additional assumption (\ref{uniqueness:condphi}) in the uniqueness theorem is therefore essential in five dimensions.

\subsection{Thin ring limit}
\label{sec:thinring}

There is a limit in which many features of the wormring become considerably clear. 
In the flat-space ring-coordinate limit (\ref{metrictilde}), the parameter $r_0$ sets
the characteristic radius of the $\phi_2$ circle, whereas the
combination $\mu r_0$ controls the transverse length scale of the geometry.
It is therefore legitimate to regard $\mu$ as measuring the ratio
between the transverse scale and the ring scale, namely the thickness parameter. 
Specifically, we have $\mu=\sqrt{g_{\phi_1\phi_1}/g_{\phi_2\phi_2}}|_{x=y=0}$. 
Accordingly, we introduce the coordinates
\begin{align}
\label{}
r=r_0 y \,, \qquad  z=r_0 \phi_2 \,,
\end{align}
and consider the scaling limit 
\begin{align}
\label{}
r_0\to \infty \,, \quad \mu \to 0\,,\quad m_0=\mu  r_0\,\textrm{: fixed}\,.
\end{align}
Since $m_0$ sets the scale of the transverse geometry, this limit can be viewed as 
the thin-ring (or large $S^1$ radius) limit. 

The limiting spacetime is 
\begin{align}
\label{string}
\D s^2=&\, -e^{-2\alpha U_0(r)} \D t^2+e^{ \alpha U_0(r)}
\left[\D z^2+\D r^2+(r^2+m_0^2)\D \Omega_2^2\right]\,, 
\\
\label{string2}
\phi=&\, \sqrt{4+3\alpha^2} U_0(r) \,,
\end{align}
where $\D \Omega_2^2=\D x^2/(1-x^2)+(1-x^2)\D \phi_1^2$ is the metric of a round two-sphere, and 
\begin{align}
\label{U0}
U_0(r)=\frac \pi 2 -\arctan \left(\frac{r}{m_0}\right)\,. 
\end{align}
Since the $z$ direction is shift-invariant, the constant time-slice has the topology $\mathbb R\times \mathbb R \times S^2$. 
One can then reduce the spacetime \`a la Kaluza-Klein as 
\begin{align}
\label{}
\D s^2=e^{\alpha U_0}\D z^2+ e^{-\frac \alpha 2 U_0} \D s_{\rm Ein}^2 \,.
\end{align}
Here, $\D s_{\rm Ein}^2$ denotes  the four-dimensional Einstein-frame metric and reads
\begin{align}
\label{EB4D}
\D s_{\rm Ein}^2 = - e^{ -\frac 32 \alpha U_0} \D t^2+e^{\frac 32 \alpha U_0}\left[\D r^2+(r^2+m_0^2)\D \Omega_2^2\right]\,.
\end{align}
This is indeed the four-dimensional Ellis-Bronnikov wormhole [see (\ref{EB}) 
with $\beta =3\alpha/4$ and $m=m_0$] with ADM masses 
\begin{align}
\label{}
M_+=\frac{3\alpha m_0}{4G_4 }\,, \qquad M_-=-\frac{3\alpha m_0e^{3\pi \alpha/4 }}{4G_4 }\,,
\end{align}
where $G_4=G_5/L$ is the four-dimensional Newton constant obtained by imposing the additional
identification $z\sim z+L$ on the limiting geometry.

We may therefore interpret the limiting geometry (\ref{string}) as 
a ``wormstring,'' representing a translationally invariant five-dimensional
geometry whose Kaluza-Klein reduction is the four-dimensional Ellis-Bronnikov wormhole.
This is analogous to the thin-ring limit of a stationary black ring, 
in which the geometry approaches that of a boosted black string.

A noteworthy feature of the wormstring (\ref{string}) and (\ref{string2})  is that it has vanishing ADM tension. 
To elucidate this property, let us consider a more general family of static, uniform wormstrings with ${\rm SO}(3)$ symmetry in the transverse directions. Starting from the four-dimensional Ellis-Bronnikov wormhole,
we perform an ${\rm O}(1,1)$ boost in the target space of the
Kaluza-Klein and phantom scalar fields, and uplift the resulting solution to five dimensions. This yields 
\begin{align}
\label{}
\D s^2=&\,-e^{-2(\beta +\gamma)U_0(r)}\D t^2+e^{4\gamma U_0(r)}\D z^2
+e^{2(\beta-\gamma)U_0(r)} \left[\D r^2+(r^2+m^2_0)\D \Omega_2^2\right]\,, \\
\phi=&\, 2\sqrt{1+\beta^2+3\gamma^2 }U_0(r)\,,
\end{align}
where $\gamma\in \mathbb R$ is related to a boost parameter, and  $U_0$ is given by (\ref{U0}). 
Setting $\gamma=0$, we obtain a direct product of the four-dimensional Ellis-Bronnikov wormhole with a line. 
This solution satisfies the field equations derived from (\ref{Lag}) and goes back to (\ref{string})  for $\beta =3\gamma (=3\alpha/4)$. 
At the one asymptotic end $r\to \infty$,  the metric can be expanded as 
\begin{align}
\label{}
g_{tt}\sim -\left(1-\frac{2m_0(\beta+\gamma)}{r}\right)\,, \qquad 
g_{ij}\sim \left(1+\frac{2m_0(\beta-\gamma)}{r}\right)\delta_{ij} \,, \qquad 
g_{zz}\sim 1+\frac{4m_0\gamma}{r}\,. 
\end{align}
Thus, the ADM mass density $\ma M$ and the ADM tension $\ma T$ along the string \cite{Harmark:2003dg}  are given by
\begin{align}
\label{}
\ma M=\frac{m_0 \beta }{G_5} \,, \qquad 
\ma T=\frac{m_0 (\beta-3\gamma)}{2G_5} \,. 
\end{align} 
The parameter $\gamma$ thus allows the tension to be varied independently of the mass density.
In particular, the $\gamma=0$ case  satisfies $\ma T=\ma M/2$. 
The infinite-radius limit of the wormring, on the other hand,
singles out precisely the tensionless branch $\beta=3\gamma$.

The same balance condition arises in the infinite-radius limit of a balanced, singly spinning vacuum black ring.
The resulting black string is boosted so that its longitudinal stress vanishes in the frame inherited 
from the ring~\cite{Elvang:2003mj,Emparan:2007wm}. 
For the wormstring, the longitudinal stress already vanishes in its rest frame. 
This explains how the thin wormring can remain in equilibrium without rotation or a conical singularity.
In this sense, the nontrivial profile of the Kaluza-Klein scalar plays a role analogous to that of rotation in the vacuum black ring.

\subsection{Disk structure}
\label{sec:disks}

We next examine two-dimensional surfaces on which the $S^1$ generated by
$\partial/\partial \phi_2 $ becomes contractible.  Setting $t=t_0$ and $x=\mp 1$, the induced metric is
\begin{align}
\D s_2^2=
\frac{r_0^2(1+\mu^2)e^{\alpha U(\mp 1,y)}}{(1\pm y)^2}
\left(\frac{\D y^2}{1-y^2}+(1-y^2)\D\phi_2^2
\right)\,. 
\end{align}
Introducing new radial coordinate $\mathsf R$ by 
\begin{align}
y=\pm \frac{\mathsf R_0^2-\mathsf R^2}{\mathsf R_0^2+\mathsf R^2}\,, \qquad 
\mathsf R_0=\sqrt{1+\mu^2}r_0\,,
\end{align}
the induced metric takes the manifestly conformally flat form
\begin{align}
\D s_2^2
=e^{\alpha U_{\mp}(\mathsf R)}
\left(\D\mathsf R^2+\mathsf R^2\D\phi_2^2\right)\,,
\end{align}
where 
\begin{align}
\label{}
U_\mp (\mathsf R)=\frac \pi 2 \pm \arctan \mu\pm \arctan \left(\frac{\mathsf R^2-\mathsf R_0^2}{
\mu(\mathsf R^2+\mathsf R_0^2)}\right)\,.  
\end{align}
The point $y=\pm 1$ corresponds to $\mathsf R=0$, where the orbit generated by
$\partial/\partial {\phi_2}$ shrinks smoothly to zero size.  Hence, for any
$y_{\rm L}\in(-1,1)$, the surface
\begin{align}
\mathsf D_+=\left\{t=t_0\,,~x=-1\,,~y_{\rm L}\leq y\leq 1\right\}
\end{align}
is a disk described by
\begin{align}
0\le\mathsf R \le\mathsf R_0\sqrt{\frac{1-y_{\rm L}}{1+y_{\rm L}}},
\qquad
\phi_2\sim\phi_2+2\pi \,.
\end{align}
Similarly, for any $y_{\rm R}\in(-1,1)$,
\begin{align}
\mathsf D_-=\left\{t=t_0,~x=1,~-1\leq y\leq y_{\rm R}\right\}
\end{align}
is also a disk, with
\begin{align}
0\le\mathsf R\le
\mathsf R_0
\sqrt{\frac{1+y_{\rm R}}{1-y_{\rm R}}},
\qquad\phi_2\sim\phi_2+2\pi \,.
\end{align}

The surface $y=0$ corresponds to $\mathsf R=\mathsf R_0$ and thus 
has no special geometric significance in either disk. 
In particular, the region $y<0$ is covered smoothly by these disk
coordinates: on $\mathsf  D_+$ it corresponds to $\mathsf R>\mathsf R_0$,
whereas on $\mathsf  D_-$ it corresponds to $\mathsf R<\mathsf R_0$.
Thus, crossing $y=0$ neither introduces a singularity nor changes the
topology of the disks.

Notice that the spacetime geometry itself does not single out
an outer boundary for either disk, i.e., $y_{\rm L}$ and $y_{\rm R}$ may be
chosen arbitrarily in $(-1,1)$.  This is in contrast to the black-ring
geometry, in which the corresponding disk naturally terminates at the
event horizon.

The existence of these disks provides a geometric interpretation of how the simple connectedness of $\Sigma$
is compatible with the $S^1\times S^2$ topology of the constant-$y$ hypersurfaces.
To see this, consider the hypersurface $y=y_0$ with $|y_0|<1$.
The $\phi_2$-orbits at the two poles $x=\pm 1$ of the $S^2$ factor represent the same generator of the fundamental group of this hypersurface. The orbit at $x=-1$ bounds a disk extending to $y=1$,
whereas the one at $x=1$ bounds a disk extending to $y=-1$.
The $S^1$ factor is therefore contractible in the ambient spatial manifold.

This argument applies equally to any smooth graph $y=y(x)$ with $|y(x)|<1$ upon setting $y_{\rm L}=y(-1)$ and $y_{\rm R}=y(1)$.
By the exchange symmetry~(\ref{discretesym}), it also applies to graphs $x=x(y)$ with the roles of the two circles interchanged. 
Thus the $S^1$ factor of either type of ringlike  throat studied in section~\ref{sec:throats} is 
contractible on both sides of the throat.

\section{Geometry of throats}
\label{sec:throats}

The geometric characterization of wormhole throats in
generic static spacetimes was developed in~\cite{Hochberg:1997wp,Ida:1999an}.
Following the variational approach of~\cite{Ida:1999an},
we define a wormhole throat as a compact, connected,
stable minimal hypersurface on a constant-time slice
that separates the two asymptotically flat ends.

To assess the stability of a minimal hypersurface, we
examine the sign of the lowest eigenvalue of the Jacobi
operator governing the second variation of the area.
The hypersurface is stable if and only if this eigenvalue
is nonnegative (see~\cite{Galloway:2011jx} for a review).

Using the axis structure described in section \ref{sec:ring}, we now seek throats separating the two asymptotically flat ends $p_\pm$ of the wormring solution.
We work on a constant-time slice with the spatial metric $g_{ij}$ given by \eqref{wormring} and \eqref{base}, and fix the background parameters $r_0$, $\mu$, and $\alpha$.

In the present setting, we seek ${\rm U}(1)^2$-invariant hypersurfaces of topology $S^1\times S^2$ (rings) or $S^3$ (spheres).
Since the principal eigenfunction of the Jacobi operator is unique up to normalization and can be chosen strictly positive, it necessarily inherits the ${\rm U}(1)^2$ symmetry of the hypersurface~\cite{Andersson:2007fh,Wang:2022MinMax}.
It therefore suffices to consider symmetry-preserving normal deformations to establish area stability against
arbitrary smooth deformations.

\subsection{Ring hypersurfaces}
\label{jp:ring-formulation}

The constant-$y$ hypersurfaces described after \eqref{domain} have topology $S^1\times S^2$.
Allowing their position to vary with $x$, we represent a ring by $y=y(x)$, with $y\in C^\infty([-1,1])$ and $|y|<1$, and denote this type by $\mathrm{R}_y$.
The $\phi_1$ circle shrinks at $x=\pm1$, so $(x,\phi_1)$ forms the $S^2$ factor, while the $\phi_2$ circle forms the $S^1$ factor.

The complementary graphs $x=x(y)$, smooth for $-1\leq y\leq1$ with $|x|<1$, define the type $\mathrm{R}_x$.
Here the $\phi_2$ circle shrinks at both endpoints, and the $\phi_1$ circle forms the $S^1$ factor.
The subscript identifies the coordinate used as the graph function.
The exchange symmetry~\eqref{discretesym} relates the two types, so we derive the variational equations for $\mathrm{R}_y$.

With primes denoting $x$ derivatives, the induced metric gives the area functional 
\begin{align}
\mathcal A[y]&=4\pi^2r_0^3\int_{-1}^{1}\mathcal L(y,y',x)\,\D x \,, 
\label{throat-area}
\end{align}
where 
\begin{align}
\label{}
\mathcal L&=\frac{e^{3\alpha U/2}}{(1-xy)^3}
\sqrt{(1+\mu^2x^2)(\mu^2+y^2)\mathcal W} \,, 
\label{throat-lagrangian}
\\
\mathcal W&=(1-y^2)(\mu^2+y^2)+(1-x^2)(1+\mu^2x^2)y'{}^2\,.
\end{align}
Consider $y_\epsilon=y+\epsilon\eta$, where $\eta$ is smooth at both axes and its endpoint values are free.
For sufficiently small $|\epsilon|$, we retain $|y_\epsilon|<1$.
The first variation $\delta\mathcal A[\eta]=\D\mathcal A[y_\epsilon]/\D\epsilon|_{\epsilon=0}$ is given by 
\begin{align}
\frac{\delta\mathcal A[\eta]}{4\pi^2r_0^3}
&=\int_{-1}^{1}\left(\mathcal L_y-\frac{\D}{\D x}\mathcal L_{y'}\right)\eta\,\D x
+\left[\mathcal L_{y'}\eta\right]_{-1}^{1}\,, 
\label{throat-first-variation}
\end{align}
where subscripts on $\mathcal L$ denote partial derivatives, and
\begin{align}
\label{}
\mathcal L_{y'}&=\frac{(1-x^2)(1+\mu^2x^2)y'}{\mathcal W}\mathcal L \,. 
\end{align}
Since the boundary term vanishes by the factor $1-x^2$,  the stationary equation is
\begin{align}
\mathcal L_y-\frac{\D}{\D x}\mathcal L_{y'}&=0\,.
\label{ELeqy}
\end{align}
For a smooth stationary solution $y_*(x)$, its regular endpoint limits give
\begin{align}
y_*'(\pm1)&=\mp y_*(\pm1)
+\frac{3\{\mu(\pm\alpha-2\mu)-(2\pm\mu\alpha)y_*(\pm1)^2\}}{4(1+\mu^2)}\,.
\label{throat-axis-condition}
\end{align}

Evaluating the partial derivatives on $y_*$, the second variation
$\delta^2\mathcal A[\eta]=\D^2\mathcal A[y_\epsilon]/\D\epsilon^2|_{\epsilon=0}$ becomes
\begin{align}
\frac{\delta^2\mathcal A[\eta]}{4\pi^2r_0^3}
&=\int_{-1}^{1}(\mathcal P\eta'^2+\mathcal Q\eta^2)\D x\,, 
\label{throat-second-variation}
\end{align}
where 
\begin{align}
\label{throat-PQ}
\mathcal P&\equiv\mathcal L_{y'y'}\,, \qquad 
\mathcal Q\equiv\mathcal L_{yy}-\frac{\D}{\D x}\mathcal L_{yy'}\,.
\end{align}
The boundary term again vanishes because $\mathcal L_{yy'}$ contains a factor $1-x^2$.
Explicitly,
\begin{align}
\mathcal P&=\frac{(1-x^2)(1+\mu^2x^2)(1-y_*^2)(\mu^2+y_*^2)}{\mathcal W^2}\mathcal L\,,
\label{throat-P-positive}
\end{align}
so $\mathcal P>0$ for $-1<x<1$ and $\mathcal P=0$ at both axes.
Integration by parts puts \eqref{throat-second-variation} in the operator form
\begin{align}
\frac{\delta^2\mathcal A[\eta]}{4\pi^2r_0^3}
&=\int_{-1}^{1}\eta\mathscr J\eta\,\D x\,, 
\label{jp:ring-operator}
\end{align}
where $\mathscr J$ represents the (reduced) Jacobi operator
\begin{align}
\label{}
\mathscr J&\equiv-\frac{\D}{\D x}\left(\mathcal P\frac{\D}{\D x}\right)+\mathcal Q\,.
\end{align}
Since the boundary term $[\mathcal P\eta\eta']_{-1}^{1}$ vanishes, $\mathscr J$ is formally self-adjoint for functions regular at both axes.

We fix the amplitude by $\int_{-1}^{1}\eta^2\,\D x=1$ and seek stationary values of the quadratic form~\eqref{jp:ring-operator}.
With a constant Lagrange multiplier $\lambda$ for this constraint, stationarity requires $\int_{-1}^{1}(\mathscr J\eta-\lambda\eta)\delta\eta\,\D x=0$.
Since $\delta\eta$ is arbitrary, this gives the eigenvalue problem
\begin{align}
\mathscr J\eta&=\lambda\eta
\label{Jacobi-eigenvalue}
\end{align}
with regularity at both axes.
Its real eigenfunctions form a complete orthonormal set $\eta_k$ ($k=0,1,\ldots$).
We order the eigenvalues as $\lambda_0\leq\lambda_1\leq\cdots$ and expand a smooth real variation as
\begin{align}
\eta=\sum_{k=0}^{\infty}a_k\eta_k\,, \qquad 
\int_{-1}^{1}\eta_j\eta_k\,\D x=\delta_{jk}\,.
\label{jp:ring-expansion}
\end{align}
Here $a_k$ are real expansion coefficients and $\delta_{jk}$ is the Kronecker delta ($j,k=0,1,\ldots$).
Substituting equation~\eqref{jp:ring-expansion} into \eqref{jp:ring-operator} gives
\begin{align}
\frac{\delta^2\mathcal A[\eta]}{4\pi^2r_0^3}
&=\sum_{k=0}^{\infty}\lambda_k a_k^2
\geq\lambda_0\sum_{k=0}^{\infty}a_k^2\,.
\label{jp:ring-spectral}
\end{align}
Thus $\lambda_0>0$ makes the second variation positive for every nonzero $\eta$, giving area stability.
If $\lambda_0<0$, choosing $\eta=\eta_0$ makes the second variation negative and gives an area-decreasing deformation.
At $\lambda_0=0$, $\eta_0$ is a marginal mode of the second variation.

For fixed $\alpha$ and $\mu\ll1$, solving \eqref{ELeqy} and \eqref{throat-axis-condition} order by order yields
\begin{align}
y(x)&=\frac{3\alpha}{4}\mu-\frac{3}{64}(16+9\alpha^2)\mu^2x+O(\mu^3)\,.
\label{smallmusol}
\end{align}
The leading term is constant, and the first correction is proportional to the Legendre polynomial $P_1(x)=x$.
This expansion supplies initial data for following the numerical branch connected to the thin-ring solution.

The leading term also follows from the wormstring metric~\eqref{string}.
With the periodic identification $z\sim z+L$ ($L>0$) used there, the area of a constant-$r$ section and its stationary radius are
\begin{align}
\mathcal A_{\rm st}(r)&=4\pi L e^{3\alpha U_0(r)/2}(r^2+m_0^2)\,, \qquad 
r_{\rm th}=\frac{3\alpha}{4}m_0\,.
\label{jp:string-area-throat}
\end{align}
Thus the scaling $r=r_0y$, $m_0=\mu r_0$ connects the ring throat in \eqref{smallmusol} to the wormstring throat.

In this limit, the functions $\ma P$ and $\ma Q$ in (\ref{throat-PQ}) are given by 
\begin{align}
\label{}
\ma P={C_{\rm R}}(1-x^2)+O(\mu)\,, \qquad 
\ma Q=2 {C_{\rm R}}+O(\mu)\,, 
\end{align}
where ${C_{\rm R}}\equiv e^{\frac 32 \alpha U_0(r_{\rm th})}=e^{\frac 34 \alpha [\pi-2 \arctan(3\alpha/4)]}>0$. 
The Jacobi operator $\mas J$ therefore has eigenvalues 
\begin{align}
\label{lambdathin}
\lambda_{\ell}= [\ell (\ell +1)+2]{C_{\rm R}}  +O(\mu)\,, 
\qquad \ell=0,1,2,... 
\end{align}
Thus, the lowest eigenvalue is $\lambda_0 =2C_{\rm R} +O(\mu)$.
This implies  the existence of a stable minimal surface of ring topology around $\mu=0$.

More precisely, upon writing $y=\mu z$, the rescaled
area functional $A[\mu z]/\mu^2$ extends smoothly to  $\mu=0$ in a neighborhood of the constant solution
$z=3\alpha/4$. The linearized Euler-Lagrange operator at this solution is proportional to $-\Delta_{S^2}+2$ on axisymmetric functions [see (\ref{lambdathin})] and is therefore invertible. 
The implicit function theorem thus guarantees the existence of a strictly stable ringlike throat for
all sufficiently small $\mu>0$ at fixed $\alpha$.

Starting from \eqref{smallmusol}, we continue $\mathrm{R}_y$ in $\mu$ and $\alpha$ using Legendre collocation.
We use Gauss-Legendre quadrature for the area and second variation.
Discretizing the latter gives a symmetric generalized eigenvalue problem with a positive mass matrix implementing the chosen normalization.

\begingroup
\setlength{\intextsep}{9pt}
\subsection{Ring profiles and stability}
\label{jp:ring-results}

Figure~\ref{jp:rings} shows the generating curves of $\mathrm R_y$ throats in the $(x,y)$ plane for several values of $\mu$.
Each curve separates $p_+$ from $p_-$ and joins the axes $x=-1$ and $x=1$.
The $\phi_1$ circle shrinks at both endpoints, while the $\phi_2$ circle has nonzero radius everywhere along the curve.
This gives the throat its $S^1\times S^2$ topology.

\begin{figure}[h]
\centering
\includegraphics[trim=0 5bp 0 7bp,width=146mm]{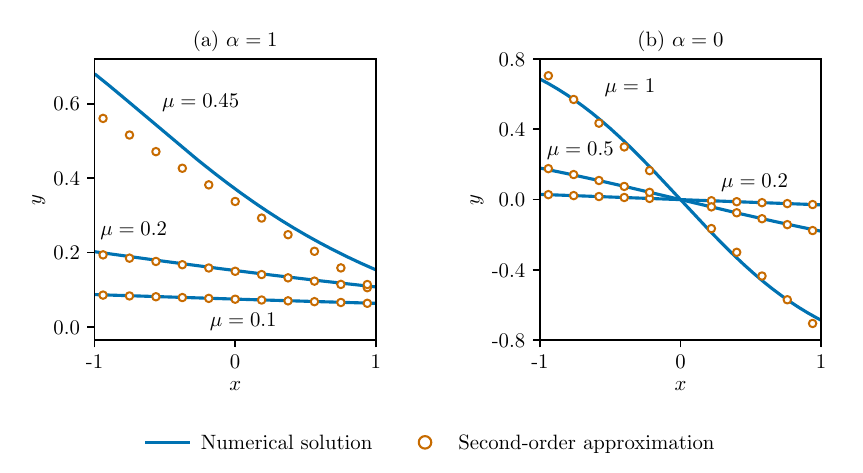}
\caption{Ring profiles for (a) $\alpha=1$ and (b) $\alpha=0$.
Solid curves show the numerical solutions for $\mathrm R_y$.
Open circles show the thin-ring approximation~\eqref{smallmusol} through order $\mu^2$.}
\label{jp:rings}
\end{figure}

As $\mu$ decreases, the profiles flatten and approach $y=0$.
In the thin-ring expansion~\eqref{smallmusol}, the term linear in $\mu$ gives the intercept at $x=0$, and the quadratic term determines the slope.
For $\alpha=0$ the linear term vanishes, and the profiles in Fig.~\ref{jp:rings}(b) pass through the origin.

For $\alpha=1$ [Fig.~\ref{jp:rings}(a)], the largest deviation from the approximation at $\mu=0.45$ occurs near $x=-1$.
As $\mu$ decreases from $0.2$ to $0.1$, the maximum absolute difference in $y$ decreases from $5.59\times10^{-3}$ to $6.63\times10^{-4}$, consistent with the $O(\mu^3)$ remainder.

\begin{figure}[h]
\centering
\includegraphics[trim=0 5bp 0 7bp,width=146mm]{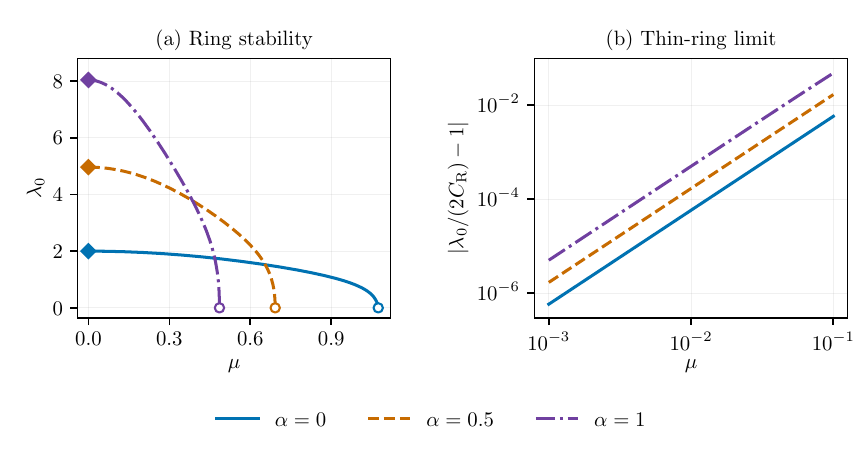}
\caption{Lowest eigenvalue of the reduced Jacobi operator for $\mathrm{R}_y$.
(a) Diamonds at $\mu=0$ give the analytic limits in \eqref{lambdathin}.
Open circles mark the stability limits.
(b) Relative deviation from $2C_{\rm R}$ on logarithmic axes.
}
\label{jp:eigenvalues}
\end{figure}

For $\alpha=0$, $0.5$ and $1$, the lowest eigenvalue stays positive up to $\mu\simeq1.074$, $0.692$ and $0.486$, respectively [Fig.~\ref{jp:eigenvalues}(a)].
In particular, the $\mu=0.45$ ring in Fig.~\ref{jp:rings}(a) has $\lambda_0\simeq2.381$.

For all three values of $\alpha$, the numerical eigenvalue approaches $2C_{\rm R}$ as $\mu\to0$, as predicted by \eqref{lambdathin}.
At $\mu=10^{-3}$ the relative deviation is below $6\times10^{-6}$ in each case [Fig.~\ref{jp:eigenvalues}(b)].
\par
\endgroup

\subsection{Spherical hypersurfaces}
\label{jp:sphere-formulation}

Spherical hypersurfaces arise from curves joining axes of different rotation circles.
To describe them, introduce angular coordinates $x=\cos\theta_1$, $y=\cos\theta_2$, in which the orbit space is the square $0\leq\theta_1,\theta_2\leq\pi$.
The asymptotic ends $p_+$ and $p_-$ lie at $(0,0)$ and $(\pi,\pi)$, respectively.
A curve enclosing $p_+$ and joining $\theta_1=0$ to $\theta_2=0$ closes into $S^3$, since different rotation circles shrink at its endpoints.
For this spherical hypersurface, denoted $\mathrm S^3_+$, we use the polar representation
\begin{align}
\theta_1&=\varrho(\vartheta)\cos\vartheta\,, \qquad 
\theta_2=\varrho(\vartheta)\sin\vartheta\,.
\label{jp:sphere-chart}
\end{align}
Here $0\leq\vartheta\leq\pi/2$, $\varrho>0$, and the curve stays inside the orbit square away from its endpoints.
At the endpoints, $0<\varrho(0),\varrho(\pi/2)<\pi$; we require a smooth even extension, hence $\varrho'=0$, while leaving the endpoint radii free.
Primes in this subsection denote $\vartheta$ derivatives.
Reflection $(\theta_1,\theta_2)\mapsto(\pi-\theta_1,\pi-\theta_2)$ gives the chart for $\mathrm S^3_-$ surrounding $p_-$.

Computing the induced metric in this representation gives
\begin{align}
\frac{\mathcal A[\varrho]}{4\pi^2r_0^3}
&=\int_0^{\pi/2}\mathcal L_{\mathrm S}(\varrho,\varrho',\vartheta)\,\D\vartheta 
\label{jp:sphere-area}\,,
\end{align}
where 
\begin{align}
\mathcal L_{\mathrm S}
&=\frac{\sqrt{g_{\phi_1\phi_1}g_{\phi_2\phi_2}}}{r_0^3}
\sqrt{g_{\theta_1\theta_1}(\varrho'\cos\vartheta-\varrho\sin\vartheta)^2
+g_{\theta_2\theta_2}(\varrho'\sin\vartheta+\varrho\cos\vartheta)^2}\,.
\label{jp:sphere-density} 
\end{align}
The metric components are evaluated on equation~\eqref{jp:sphere-chart}, and the subscript $\mathrm S$ stands for sphere.
$g_{ij}$ is understood to represent the induced metric components of a constant time slice written in the coordinates (\ref{jp:sphere-chart}). 

For $\varrho_\epsilon=\varrho+\epsilon\zeta$, we impose the same even regularity on $\zeta$ at both endpoints.
Subscripts after a comma denote partial derivatives with respect to the arguments.
Since $\mathcal L_{\mathrm S,\varrho'}=0$ at both axes, the boundary term in the first variation vanishes and stationarity gives
\begin{align}
\mathcal L_{\mathrm S,\varrho}
-\frac{\D}{\D\vartheta}\mathcal L_{\mathrm S,\varrho'}&=0\,.
\label{jp:sphere-EL}
\end{align}

Evaluating the density derivatives on the stationary solution, we obtain
\begin{align}
\frac{\delta^2\mathcal A[\zeta]}{4\pi^2r_0^3}
&=\int_0^{\pi/2}\left[
\mathcal L_{\mathrm S,\varrho'\varrho'}\zeta'^2
+2\mathcal L_{\mathrm S,\varrho\varrho'}\zeta\zeta'
+\mathcal L_{\mathrm S,\varrho\varrho}\zeta^2\right]\D\vartheta\,.
\label{jp:sphere-second}
\end{align}
Both $\mathcal L_{\mathrm S,\varrho\varrho'}$ and $\mathcal L_{\mathrm S,\varrho'\varrho'}$ vanish at the axes, so integration by parts produces no boundary term.
We therefore need to solve
\begin{align}
-\frac{\D}{\D\vartheta}\left(\mathcal L_{\mathrm S,\varrho'\varrho'}\zeta'\right)
+\left(\mathcal L_{\mathrm S,\varrho\varrho}
-\frac{\D}{\D\vartheta}\mathcal L_{\mathrm S,\varrho\varrho'}\right)\zeta
=\lambda\sin(2\vartheta)\zeta\,, \qquad 
\int_0^{\pi/2}\sin(2\vartheta)\zeta^2\,\D\vartheta=1\,, 
\label{jp:sphere-eigenvalue}
\end{align}
with regularity at both axes.
The weight $\sin(2\vartheta)$ is positive in the interior and vanishes at the axes.
The sign of the lowest eigenvalue determines area stability by the argument in Sec.~\ref{jp:ring-formulation}, with orthonormality defined using this weight.

It is enlightening to seek a perturbative solution to (\ref{jp:sphere-EL}), as in the case of the thin ring limit.
As demonstrated in appendix~\ref{sec:pointEGlimit}, spherical symmetry is restored in the limit $\alpha\to+\infty$
and $r_0\to 0$ with $\alpha r_0^2$ held fixed. 
To leading order, equation (\ref{EGpoint:xytorhotheta}) gives
$\varrho\simeq 2r_0\sqrt{1+\mu^2}/\rho$ and
$\vartheta\simeq\theta$.
The round minimal three-sphere at
$\rho^2=2\mu\alpha r_0^2$ in the limiting
Ellis-Gibbons geometry thus corresponds to
$\varrho=\varrho_0\equiv\sqrt{2(1+\mu^2)/(\mu\alpha)}$.
For fixed $\mu>0$, expanding (\ref{jp:sphere-EL})
in powers of $\alpha^{-1}$ and imposing regularity
at both axes, we obtain
\begin{align}
\label{jp:sphere-expansion}
\varrho(\vartheta)=\varrho_0\left[
1-\frac{36(\mu^2-1)\cos 2\vartheta
+7(1+\mu^2)(3+\cos 4\vartheta)}{168\mu\alpha}
+O(\alpha^{-2})\right]\,.
\end{align}
The corresponding expansion for $\mathrm{S}^3_-$
as $\alpha\to-\infty$ follows by reflection.

The stability analysis closely parallels that of the
thin-ring limit.
Evaluating the coefficients in
(\ref{jp:sphere-eigenvalue}) on
(\ref{jp:sphere-expansion}), we find, to leading order,
\begin{align}
\mathcal L_{\mathrm S,\varrho'\varrho'}
\simeq C_{\rm S}\sin(2\vartheta)\,,\qquad
\mathcal L_{\mathrm S,\varrho\varrho}
-\frac{\D}{\D\vartheta}
\mathcal L_{\mathrm S,\varrho\varrho'}
\simeq 6C_{\rm S}\sin(2\vartheta)\,, \qquad 
C_{\rm S}\equiv
\frac{e^{3/2}(\mu\alpha)^{5/2}}{\sqrt{2}(1+\mu^2)}\,.
\end{align}
Dividing (\ref{jp:sphere-eigenvalue}) by the weight
$\sin(2\vartheta)$, we obtain the leading-order
reduced Jacobi operator
\begin{align}
\mathscr J_{\rm S}^{(0)}
=C_{\rm S}\left[
-\frac{1}{\sin 2\vartheta}
\frac{\D}{\D\vartheta}
\left(\sin 2\vartheta\frac{\D}{\D\vartheta}\right)
+6\right]\,.
\end{align}
Its regular eigenfunctions are the Legendre polynomials
$P_\ell(\cos 2\vartheta)$.
The eigenvalues of (\ref{jp:sphere-eigenvalue})
therefore admit the asymptotic expansion
\begin{align}
\lambda_\ell
=C_{\rm S}\left[4\ell(\ell+1)+6
+O(\alpha^{-1})\right]\,,
\qquad \ell=0,1,2,\ldots\,.
\end{align}

Upon expressing the profile in terms of
$\varrho/\varrho_0$ and removing the overall
multiplicative factor $C_{\rm S}\varrho_0^2$
from the dimensionless area functional, the resulting functional extends smoothly to $\alpha^{-1}=0$ in a neighborhood of $\varrho=\varrho_0$. 
Since the limiting linearized operator $C_{\rm S}^{-1}\mathscr J_{\rm S}^{(0)}$
is strictly positive and hence invertible, the implicit function theorem, together with
continuity of the lowest eigenvalue, guarantees the existence of a locally unique, strictly stable
spherical throat for all sufficiently large
$\alpha$ at fixed $\mu>0$.

\subsection{Coexistence of ring and spherical throats}

The exchange symmetry~\eqref{discretesym} interchanges $\mathrm{R}_y$ and $\mathrm{R}_x$ and preserves each spherical type.
With the type indicated by a superscript and $r_0$ fixed, the areas satisfy
\begin{align}
\mathcal A^{\mathrm{R}_x}(\mu,\alpha)
=\mu^3\mathcal A^{\mathrm{R}_y}(1/\mu,\alpha)\,, \qquad 
\mathcal A^{\mathrm S_\pm}(\mu,\alpha)
=\mu^3\mathcal A^{\mathrm S_\pm}(1/\mu,\alpha)\,.
\label{jp:exchange}
\end{align}
Reflection $(x,y)\to(-x,-y)$ relates $\alpha$ to $-\alpha$, preserving each ring type and interchanging $\mathrm S^3_+$ and $\mathrm S^3_-$.
Since $U(-x,-y)=\pi-U(x,y)$, at fixed $\mu,r_0$ we have
\begin{align}
 \mathcal A^{\mathrm S_-}(\mu,\alpha)
=e^{3\pi\alpha/2}\mathcal A^{\mathrm S_+}(\mu,-\alpha)\,.
\label{jp:reflection}
\end{align}
Both transformations rescale the corresponding areas and second variations by a positive factor and preserve stability and area ordering.
Comparisons between candidates always use the same $\alpha,\mu,r_0$.

For spheres, we expand $\varrho$ in $\cos(2\ell\vartheta)$ ($\ell=0,1,\ldots$) and impose stationarity of the area with respect to the expansion coefficients.

The profiles and area sections shown here use 80 basis functions for rings and 64 for spheres, except at the stability limits.
Increasing these to 96 and 80 at six representative points changes the dimensionless area by less than $3\times10^{-14}$ and the lowest eigenvalue by less than $3\times10^{-12}$.
We locate a stability limit by the vanishing lowest eigenvalue and an equal-area point by equality of the areas of two stable solutions.

\begin{figure}[htbp]
\centering\color{black}
\includegraphics[width=146mm]{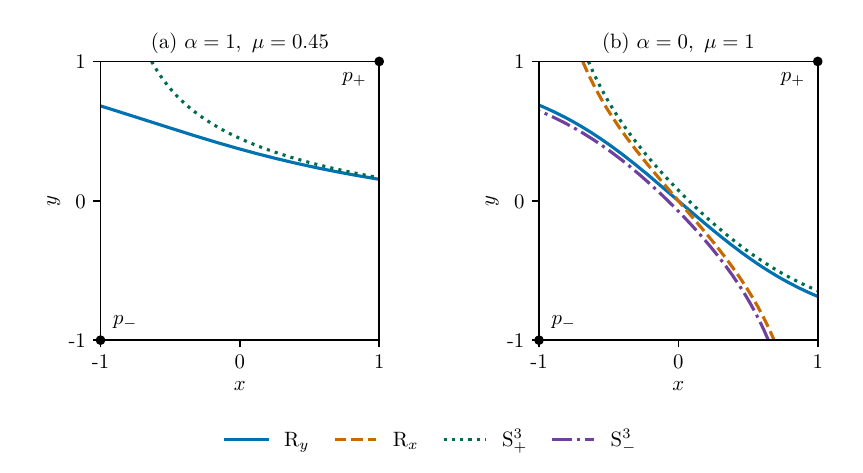}
\caption{Generating curves of stable minimal hypersurfaces in the $(x,y)$ plane.
(a) $\mathrm{R}_y$ and $\mathrm S^3_+$ at $\alpha=1,\mu=0.45$.
(b) Four coexisting types at $\alpha=0,\mu=1$.
$\mathrm{R}_y$, $\mathrm{R}_x$, $\mathrm S^3_+$, and $\mathrm S^3_-$ are shown by solid, dashed, dotted, and dash-dotted lines, respectively; this convention also applies below.
Black dots mark the asymptotic ends $p_\pm$.
Each hypersurface closes smoothly at the endpoint rotation axes.}
\label{jp:profiles}
\end{figure}

Figure~\ref{jp:profiles} shows generating curves of stable hypersurfaces coexisting in the same background.
At $\alpha=1,\mu=0.45$ [Fig.~\ref{jp:profiles}(a)], stable $\mathrm{R}_y$ and $\mathrm S^3_+$ hypersurfaces coexist.
At $\alpha=0,\mu=1$ [Fig.~\ref{jp:profiles}(b)], all four types $\mathrm{R}_y$, $\mathrm{R}_x$, $\mathrm S^3_+$, and $\mathrm S^3_-$ are stable.

When the two rings ${\rm R}_x$  and ${\rm R}_y$  coexist, the two curves necessarily intersect in the $xy$-plane by definition. When moving from the endpoint $p_+$ to $p_-$, one first passes through the throat 
${\rm S}^3_+$, then through the ring ${\rm R}_x$  (or ${\rm R}_y$, depending on the path), next through the other ring, and finally through ${\rm S}^3_-$. In this way, depending on the parameters, the wormring solution exhibits a complex multi-throat structure.

It is instructive to compare our results with previous studies of apparent horizons in momentarily static
initial data in five dimensions~\cite{Ida:2002hg}.
They considered a uniform circular line source and found a range of ring radii for
which a minimal hypersurface of topology $S^3$ encloses
another of topology $S^1\times S^2$.
Subsequently, reference~\cite{Yamada:2009tr}
investigated a homogeneous toroidal matter distribution
of finite thickness and observed a transition from
spherical to ringlike apparent horizons as the ring
radius increased, without finding any evidence of
coexistence in the sequence of initial data explored.
In the present case, minimal hypersurfaces of both
topologies coexist in an exact, globally regular static
spacetime.
Furthermore, as we show below, both branches remain
stable under area variations even as their relative
ordering in area reverses.

\begin{figure}[h]
\centering\color{black}
\includegraphics[width=146mm]{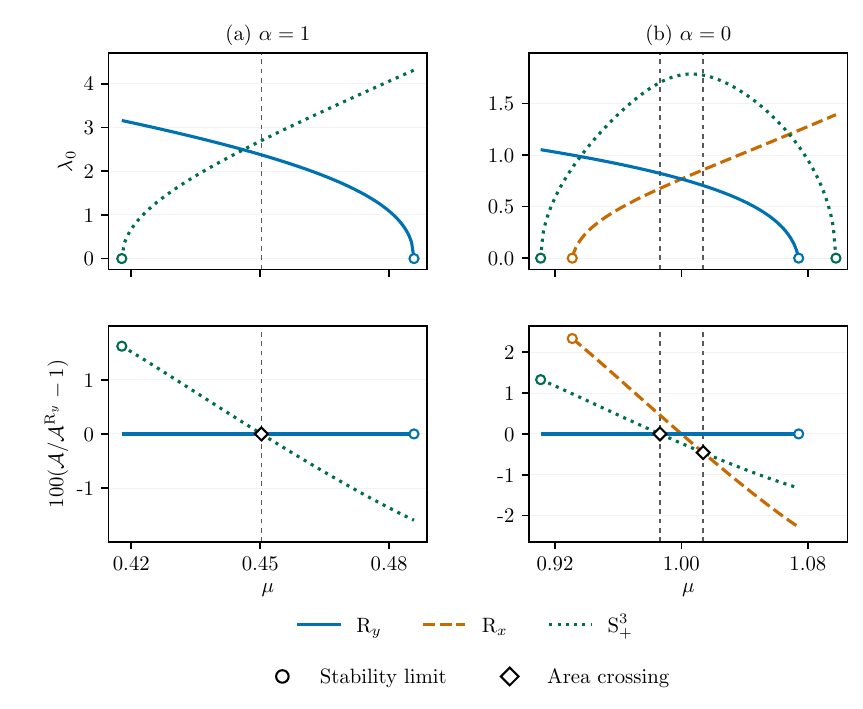}
\caption{Lowest eigenvalues (top) and relative areas in percent with respect to $\mathrm R_y$ (bottom) for (a) $\alpha=1$ and (b) $\alpha=0$.
In (b) the $\mathrm S^3_+$ and $\mathrm S^3_-$ curves coincide. The $\mathrm R_x$ branch and the part of the spherical branch with $\mu>1$ follow by exchange symmetry.
The relative areas are shown over the interval in which $\mathrm R_y$ and $\mathrm S^3_+$ coexist.
The eigenvalue normalizations are given in \eqref{jp:ring-expansion} and \eqref{jp:sphere-eigenvalue}.
Open circles mark stability limits. Diamonds and vertical dashed lines mark changes of the least-area type among the displayed stable branches.}
\label{jp:areas}
\end{figure}

Figure~\ref{jp:areas} shows the lowest eigenvalues along the stable branches (top) and the relative areas of the coexisting throats (bottom).
For $\alpha=1$ [Fig.~\ref{jp:areas}(a)], $\mathrm{R}_y$ and $\mathrm S^3_+$ have equal areas at $\mu\simeq0.4503$.
At this crossing the lowest eigenvalues of the ring and sphere are approximately $2.373$ and $2.699$, respectively.
The ring loses stability only at $\mu\simeq0.486$.

For $\alpha=0$ [Fig.~\ref{jp:areas}(b)], the lowest eigenvalue of $\mathrm{R}_y$ decreases to zero at $\mu\simeq1.074$ as $\mu$ increases.
The two spherical types have coincident eigenvalue curves, positive between the stability limits $\mu\simeq0.9109$ and $\mu\simeq1.098$ and zero at those limits.

Among the stable branches followed at $\alpha=0$, the least-area type changes from $\mathrm{R}_y$ to the two spheres at $\mu\simeq0.9864$, then from the spheres to $\mathrm{R}_x$ at $\mu\simeq1.014$.
The two spheres have equal areas throughout the intermediate interval.
At $\mu=1$, the dimensionless area $\mathcal A/(4\pi^2r_0^3)$ is approximately $1.679$ for either ring and $1.675$ for either sphere.
The spherical area is about $0.23\%$ smaller.

The stability limits and equal-area boundaries inherit the exchange and reflection symmetries in Eqs.~\eqref{jp:exchange} and \eqref{jp:reflection}.
Under $\mu\mapsto1/\mu$, the upper stability limit of $\mathrm{R}_y$ is paired with the lower limit of $\mathrm{R}_x$, and the two limits of each spherical type are exchanged.
Both competing branches remain stable where their area ordering changes.

\begin{figure}[h]
\centering\color{black}
\includegraphics[width=146mm,trim=0 4bp 0 4bp]{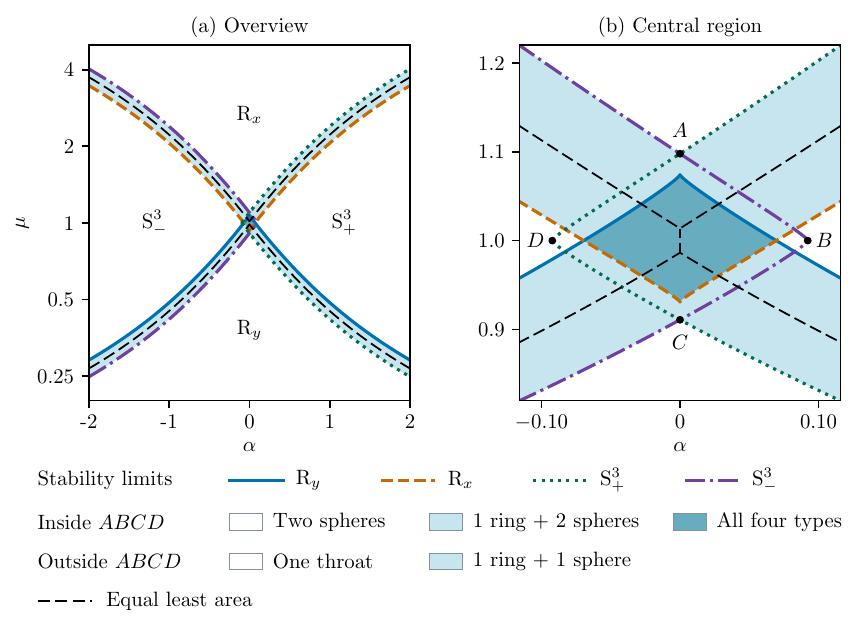}
\caption{Coexistence of stable wormhole throats in the $(\alpha,\mu)$ plane.
(a) The labels indicate the throat type of least area among the stable branches studied.
(b) Enlargement near $\alpha=0,\mu=1$.
Colored curves mark stability limits. Two or more types share the least area along the black dashed lines.}
\label{jp:regions}
\end{figure}

Figure~\ref{jp:regions} summarizes the stability limits and area crossings for $-2\leq\alpha\leq2$.
In Fig.~\ref{jp:regions}(b), the stability limits of the two spherical types enclose the diamond $ABCD$ in which both spheres are stable.
At $\alpha=0$, the two spheres share the same upper stability limit at $A$ ($\mu\simeq1.098$) and the same lower limit at $C$ ($\mu\simeq0.9109$).
The stability regions of $\mathrm S^3_+$ and $\mathrm S^3_-$ end at $D$ ($\alpha\simeq-0.0922$) and $B$ ($\alpha\simeq0.0922$), respectively, both at $\mu=1$.

Inside $ABCD$, only the two spheres are stable in the white regions.
In the light blue regions they coexist with one ring, $\mathrm R_x$ above $\mu=1$ or $\mathrm R_y$ below it.
Wherever both rings are stable, both spheres are also stable.
This fourfold coexistence occupies the dark blue region and extends from $\mu\simeq0.931$ to $\mu\simeq1.074$ at $\alpha=0$.

Outside $ABCD$, the light blue bands contain one ring and one sphere.
The ring is $R_x$ in the two upper bands and $R_y$ in the two lower bands.
The sphere is $\mathrm S^3_+$ for $\alpha>0$ and $\mathrm S^3_-$ for $\alpha<0$.
In the white regions outside $ABCD$, only the type indicated in Fig.~\ref{jp:regions}(a) is stable among the branches studied.

Among these branches, $\mathrm{R}_y$ has the least area at small $\mu$, $\mathrm{R}_x$ at large $\mu$, and a sphere in between [Fig.~\ref{jp:regions}(a)].
The preferred sphere is $\mathrm S^3_+$ for $\alpha>0$ and $\mathrm S^3_-$ for $\alpha<0$.
The vertical dashed segment at $\alpha=0$ in Fig.~\ref{jp:regions}(b) extends between the two area crossings in Fig.~\ref{jp:areas}(b).
Both spheres share the least area along this segment, with $\mathrm R_y$ joining them at the lower endpoint and $\mathrm R_x$ at the upper endpoint.

It is instructive to examine the asymptotic behavior of
the phase boundary that separates the regions in which ring and spherical throats have the least area. 
To this end, we consider the limit $\alpha\to\infty$
with $\alpha\mu$ held fixed, which yields the ring-source
Ellis-Gibbons geometry discussed in appendix~\ref{sec:ringEGlimit}.
In this limit, the area functional and its first and
second variations depend on $\alpha$ and $\mu$ only
through the combination $\alpha\mu$.
The critical value at which the two branches have equal
area is numerically found to be $\alpha\mu\simeq 0.5820$.

Including the next-to-leading-order correction, we obtain
the asymptotic form of the phase boundary
\begin{align}
\label{asymptoticboundary}
\mu_{\rm c}(\alpha)\simeq
\frac{0.5820}{\alpha}-\frac{0.2256}{\alpha^3} \,.
\end{align}
Already at $\alpha=2$, this approximation gives
$\mu_{\rm c}(2)\simeq 0.2628$, in good agreement with figure~\ref{jp:regions}.
The corresponding phase boundary for $\mu>1$ follows
immediately from the discrete symmetry (\ref{discretesym})
and is given by $\ti \mu_{\rm c}=1/\mu_{\rm c}(\alpha)$.

As $\alpha\to+\infty$, the interval $\mu_{\rm c}(\alpha)<\mu<1/\mu_{\rm c}(\alpha)$
eventually contains every fixed $\mu>0$. 
This is consistent with the point-source Ellis-Gibbons 
limit of appendix~\ref{sec:pointEGlimit}, in which $r_0\to 0$ with  $m_{\rm EG}=\alpha r_0^2$ held fixed.
The limiting spatial geometry admits a strictly stable minimal three-sphere at $\rho^2=2\mu m_{\rm EG}$.

\par\color{black}
\FloatBarrier


\section{Concluding remarks}
\label{sec:conclusion}

In this paper, we have constructed a three-parameter family of exact, static, biaxially symmetric wormhole solutions in five-dimensional Einstein gravity coupled to a single phantom scalar field. To the best of our knowledge, these solutions constitute the first explicit examples of regular  wormholes that are asymptotically flat at both ends in five dimensions and admit, for a certain range of parameters, a throat of topology $S^1\times S^2$. The spacetime is horizonless, geodesically complete, and free of curvature and conical singularities. The wormring shares several intriguing features with the rotating black ring. Its construction closely parallels that of the black ring, involving a Kaluza-Klein uplift of a four-dimensional
wormhole C-metric followed by a double Wick rotation. Furthermore, the $S^1$ factor of the ringlike throat is
contractible in the ambient spatial manifold, and the infinite-radius limit yields a uniform wormstring with
vanishing ADM tension.

A salient feature of the wormring is its continuous nonuniqueness at fixed asymptotic charges. 
Even when the ADM mass and scalar charge at both ends are held fixed, the dimensionless parameter $\mu$ controlling
the relative thickness of the ring remains free.  Moreover, a five-dimensional Ellis-Bronnikov wormhole can 
have precisely the same ADM mass and scalar charge as a wormring at a given asymptotic end.
In the ultrastatic case, the charges can be matched at both ends simultaneously.

We have also established a sharp inequality $\ma D\geq\pi$ on the asymptotic data of regular, static wormholes with two
asymptotically flat ends in $n\geq4$ spacetime dimensions, with equality if and only if the spacetime belongs to the
Ellis-Bronnikov family. By contrast, the wormring family satisfies $\ma D_{\rm ring}=2\pi/\sqrt{3}$, irrespective of its parameters. The existence of the wormring thus demonstrates that the
restriction on the asymptotic data in Theorem~\ref{th:uni} cannot be dispensed with in five dimensions.
As demonstrated in appendix~\ref{sec:target}, $\ma D$ measures the normalized proper time along the
timelike geodesic joining the two asymptotic values of the fields in the target space.
Expressed in terms of the proper time $\Delta\tau$, our lower bound coincides with the total target-space
proper time for spherically symmetric, asymptotically flat Euclidean wormholes in $n-1$ dimensions. 
This is the distance related to  the proposed imaginary distance bound~\cite{Maldacena:2026jqd}.

Equally striking is the fact that a single wormring geometry can accommodate multiple stable throats of different topologies. At the ultrastatic self-dual point $(\alpha,\mu)=(0,1)$ of parameters, our numerical analysis 
reveals four coexisting strictly stable minimal hypersurfaces separating the two ends, two of
topology $S^1\times S^2$ and two of topology $S^3$. As the parameters vary, the areas of a ringlike
throat and a spherical throat can cross while both throats remain strictly stable. 
Even at fixed asymptotic charges, the topology of the least-area throat among the branches studied
here can therefore change. Thus, even a single wormring can harbor throats galore.

The dynamical stability of the wormring under coupled perturbations of the metric and the scalar field remains an open problem. In this regard, the rich spectrum of instabilities exhibited by five-dimensional black rings is particularly suggestive. These include the axisymmetric instability of fat black
rings~\cite{Figueras:2011he}, as well as the
nonaxisymmetric Gregory-Laflamme~\cite{Gregory:1993vy}
and elastic instabilities of thin black rings~\cite{Figueras:2015hkb}.
It would be interesting to investigate whether analogous
instabilities arise in the wormring and how they interplay
with the radial instability characteristic of the Ellis-Bronnikov wormhole~\cite{Torii:2013xba}. 

Finally, it is instructive to place the wormring in the
broader context of the topological classification of
five-dimensional stationary black holes~\cite{Hollands:2010qy}.
Although the phantom scalar violates the null energy
condition, the underlying classification of circle actions
on four-manifolds can still be exploited if simple
connectedness is imposed independently.
Suppose that the spatial slice $\Sigma$ is simply connected
and spin, and that it admits an effective $\mathrm{U}(1)$
action extending smoothly to the compactification
$\bar{\Sigma}=\Sigma\cup\{p_+,p_-\}$.
The classification of circle actions on closed, simply
connected four-manifolds then implies that
\begin{align}
\Sigma \cong
\left[\mathop{\#}_{i=1}^{k}(S^2\times S^2)\right]
\setminus\{p_+,p_-\} \,,
\end{align}
where the spin condition excludes $\mathbb{CP}^2$ summands
of either orientation, and the connected sum for $k=0$
is understood to be $S^4$.
The five-dimensional Ellis-Bronnikov wormhole corresponds
to $k=0$, whereas the wormring realizes the first
nontrivial case $k=1$.
It would be interesting to explore whether Einstein gravity
coupled to a single phantom scalar field admits regular,
static wormholes with $k\geq2$.

This topological perspective also sheds new light on the
rigidity inequality (\ref{rigidity}).
The Ellis-Bronnikov and wormring families are characterized
by $\ma D=\pi$ and $\ma D=2\pi/\sqrt{3}$, respectively. 
Remarkably, this value is insensitive to the parameters ($\mu$, $r_0$, $\alpha$). 
Uncovering the geometric origin behind this universality merits further investigation. 
Also, it remains to be seen whether regular wormholes  
can exist in the intervening range
\begin{align}
\pi<\ma D<\frac{2}{\sqrt{3}}\pi\,, 
\end{align}
or whether there exists a genuine gap above the rigidity bound. 
These observations would suggest the possibility of a sharper rigidity inequality that depends explicitly on the topology of the spatial manifold.

\acknowledgments
This work is partially supported by KAKENHI Grant Numbers 25K07309 (MN), 
 JP22K03623 (UM), and JP24K21170, JP24K07029, JP25K07290 (TT). 
The authors acknowledge the use of ChatGPT-6.3 (OpenAI) for assistance with 
analytic and numerical computations, technical discussions, and preparation of the manuscript.

\appendix


\section{Uniqueness theorem for static wormholes}
\label{sec:uniqueness}

The proof of the four-dimensional uniqueness theorem in~\cite{Yazadjiev:2017twg} relies on the positive 
mass theorem. In this appendix, we prove Theorem~\ref{th:uni} for $n\ge 4$ using a divergence identity constructed from
a symmetric trace-free tensor, following the prescription developed in~\cite{Nozawa:2018kfk}. 
We then give a geometric interpretation of the sharp bound~(\ref{rigidity}) in terms of the target-space
geometry.

\subsection{Divergence identity and proof of uniqueness}

Consider a smooth, connected, geodesically complete,
static spacetime with precisely two asymptotically flat ends,
a strictly positive lapse function, and no inner boundaries.
In the static coordinates (\ref{staticmetric}), 
the field equations derived from (\ref{Lag}) are 
\begin{align}
\label{uniqueness:eq}
{}^{(h)\!}R_{ij}=\frac {n-2}{n-3} D_i \ln V D_j \ln V -\frac 12 D_i \phi D_j \phi \,, \qquad 
D^2 (\ln V)=0 \,, \qquad D^2 \phi=0 \,,
\end{align}
where ${}^{(h)\!}R_{ij}$ and $D_i$ denote the Ricci tensor and the covariant derivative
for the ($n-1$)-dimensional Einstein frame metric $h_{ij}$, respectively. 
The metric and the scalar field obey the asymptotically flat boundary conditions
(\ref{BCn}) at both ends. 
We can set $V_+=1$ by an appropriate scaling of $t$. 
Since $\phi$ obeys the linear equation $D^2 \phi=0$, the 
 maximum principle implies that  $\phi$ does not admit a maximum and a minimum in the interior. 
Changing the sign of $\phi$ if necessary, we can set the following condition without loss of generality
\begin{align}
\label{}
\phi_+ <\phi < \phi_- \,. 
\end{align}
Note that the maximum principle implies that the scalar field becomes trivial $D_i \phi=0$ for $\phi_+=\phi_-$, which we shall not consider hereafter, since it contradicts the existence of two asymptotic ends. 

Defining 
\begin{align}
\label{}
F \equiv \ln V-b (\phi-\phi_+) \,, \qquad b \equiv \frac{\ln V_-}{\phi_--\phi_+} \,,
\end{align}
the  function $F$ vanishes at both asymptotic ends. 
By (\ref{uniqueness:eq}), we have 
\begin{align}
\label{}
D_i (F D^i F)=(DF)^2 \,.  
\end{align}
Integration of this equation over the constant timeslice $\Sigma$ with boundaries 
$\partial \Sigma=\{S_+^\infty , S_-^{\infty}\}$ gives
\begin{align}
\label{}
\int_{\partial \Sigma} F D_i F \D S^i =\int _\Sigma (D F)^2 \D \Sigma \ge 0 \,. 
\end{align}
One can verify that  the surface term vanishes under the present boundary conditions
(\ref{BCn}), yielding  $(DF)^2=0$, i.e., $F$ is a constant. By evaluating at  asymptotic ends, 
this constant is zero. 
We therefore have
\begin{align}
\label{lnV}
\ln V=b (\phi-\phi_+)\,.  
\end{align}
Evaluating this equation to order $O(1/r^{n-3})$, we arrive at
\begin{align}
\label{uniqueness:bsol}
m_\pm=-b q_\pm \,.
\end{align}
Integrating $D^2 \phi=0$ over $\Sigma$, we obtain $q_+=-q_-$. 
Moreover, integration of $D_i(\phi D^i \phi)=(D \phi)^2$  yields
\begin{align}
\int_\Sigma (D\phi)^2\D\Sigma
=(n-3)\Omega_{n-2} q_+(\phi_- - \phi_+)>0\,, 
\end{align}
leading to $q_+>0$.

The system then reduces to 
\begin{align}
\label{uniqueness:eq2}
R_{ij}=-C D_i \phi D_j \phi \,, \qquad 
D^2 \phi=0\,, \qquad 
C\equiv \frac{1}{2} -\frac{n-2}{n-3}b^2 \,. 
\end{align}
Writing $Z\equiv (D \phi)^2$, equation (\ref{uniqueness:eq2}) gives  
\begin{align}
\label{}
D^2 Z=2 \left(|D_i D_j \phi|^2 -C Z^2 \right)\,.
\end{align}
Integrating this over $\Sigma$, one finds that the surface integral vanishes, 
due to $D_i Z=O(1/r^{2n-3})$. Suppose that $C\le 0$, the vanishing of the integrand of the 
volume integral yields 
\begin{align}
\label{}
D_i D_j \phi =0 \,,
\end{align}
leading to $D_i Z=0$. It follows that $Z=(D\phi)^2 $ is a constant, 
which turns out to vanish by the boundary conditions (\ref{BCn}). 
This implies the trivial scalar field $D_i \phi=0$, giving rise to a contradiction. 
Thus, we conclude $C>0$, i.e., 
\begin{align}
\label{uniqueness:MD}
m_\pm ^2 <\frac{n-3}{2(n-2)}q_\pm^2 \,. 
\end{align}
It follows that the scalar charge must be sufficiently
large to support the wormhole geometry. Geometrically, this requires that the Ricci tensor of
the Einstein-frame metric admit a negative eigenvalue along the scalar-gradient direction wherever
$D_i\phi\neq 0$.\footnote{
The necessity of such a negative-Ricci direction can
also be understood from the Bishop-Gromov volume comparison theorem (see, e.g., Theorem 4.1 of~\cite{Wei:2006}).
For a complete Riemannian manifold with nonnegative Ricci curvature, the volume of a geodesic ball cannot
exceed that of a Euclidean ball of the same radius. The presence of two asymptotically flat ends, however,
implies that the ratio of these volumes approaches two as the radius tends to infinity.
The same argument applied to (\ref{uniqueness:eq}) also rules out a constant scalar field.
}

Writing 
\begin{align}
\label{uniqueness:u}
u\equiv c (\phi-\phi_+)\,, \qquad 
c \equiv \sqrt{\frac{n-3}{2(n-2)}-b^2} \,,
\end{align}
the system simplifies to 
\begin{align}
\label{}
{}^{(h)\!}R_{ij}=-\frac{n-2}{n-3}D_i u D_j u\,, \qquad D^2 u=0 \,. 
\end{align}
Then the maximum principle implies $0<u<u_{\rm max} $, 
where 
\begin{align}
\label{}
u_{\rm max} \equiv c(\phi_--\phi_+)=\ma D>0 \,.
\end{align}

We now impose the additional condition
\begin{align}
\label{condu}
(0<)u_{\rm max} \le \pi \,.
\end{align}
Under this assumption, $0<u<u_{\rm max}\le \pi $. Following the prescription in  \cite{Nozawa:2018kfk},  
one can then define the following symmetric and traceless tensor
\begin{align}
\label{uniqueness:Hij}
H_{ij} \equiv D_i D_j u+\frac{\cot u}{n-3} \left(W h_{ij}-(n-1)D_i u D_j u\right)\,, \qquad 
W\equiv (D u)^2 \,. 
\end{align}
As we will see, this tensor measures the obstruction to the spherical symmetry. 
Using 
\begin{align}
\label{}
D_iD^i W=&\,2 |D_iD_j u|^2 -2\frac{n-2}{n-3}W^2  \,, 
\\
|H_{ij}|^2=&\,|D_iD_j u|^2-2\frac{n-1}{n-3}\cot u D^i u D^ju D_iD_j u 
+\frac{(n-1)(n-2)}{(n-3)^2}W^2\cot^2 u \,,
\end{align}
we obtain the following divergence equation
\begin{align}
\label{divJ}
D_i J^i 
=\frac{2}{(\sin u)^{\frac{2}{n-3}}} |H_{ij}|^2 \,, 
\end{align}
where
\begin{align}
\label{}
J^i \equiv \sin^2u\, D^i \left(\frac{W}{(\sin u)^{\frac{2(n-2)}{n-3}} }\right)
=\frac{2 H^i{}_j D^j u}{(\sin u)^{2/(n-3)}}\,.
\end{align}
Due to $W=O(1/r^{2(n-2)})$, $u_+=O(1/r^{n-3})$
and $u_-=u_{\rm max}+O(1/r^{n-3})$, we have $J^i=O(1/r^{2n-5})$. 
Therefore, if we integrate  equation (\ref{divJ}) over the constant timeslice $\Sigma$,
 the surface integral vanishes. We  therefore conclude $H_{ij}=0$.

Finally we demonstrate that the solution is spherically symmetric.
The equation $H_{ij}D^j u=0$ is integrated to give 
\begin{align}
\label{}
W =C_0 (\sin u)^{\frac{2(n-2)}{n-3}}\,, \qquad C_0 >0 \,. 
\end{align}
Asymptotic flatness at the end $u=0$ implies $C_0=(n-3)^2/(c q_+)^{2/(n-3)}$. 
At both asymptotic ends, we must have $(Du)^2\to 0$, which is possible 
only for $u_{\rm max}=\pi$, i.e., 
\begin{align}
\label{cond}
(\phi_--\phi_+)\sqrt{\frac{n-3}{2(n-2)}-b^2} = \pi \,. 
\end{align}
Writing 
\begin{align}
\label{}
m\equiv  cq_+ \,, \qquad  \beta \equiv -\frac{b}{c}\,, 
\end{align}
the second relation and (\ref{uniqueness:u}) imply
\begin{align}
\label{}
c=\sqrt{\frac{n-3}{2(n-2)(1+\beta^2)}}\,, \qquad V=e^{-\beta u} \,. 
\end{align}

 To establish the spherical symmetry when $H_{ij}=0$, 
we foliate $\Sigma $ by the level set of $u$ as
\begin{align}
\label{}
h_{ij}\D x^i \D x^j =\frac{\D u^2}{W}+\gamma_{AB}(u,z) \D z^A \D z^B \,.
\end{align}
Since $W>0$ throughout the interior, the scalar field $u$
has no critical points, and its level sets provide a smooth
foliation of the spatial hypersurface.
From  $H_{AB}=0$, we have 
$\partial _u \gamma_{AB}=-2\cot u \gamma_{AB}/(n-3)$, 
thus the constant $u$-surface is totally umbilic
\begin{align}
\label{}
\gamma_{AB}(u,z)= \frac{m^{\frac 2{n-3}}}{(\sin u)^{\frac{2}{n-3}}}\hat \gamma_{AB}(z) \,. 
\end{align}
The asymptotic flatness implies that $\hat \gamma_{AB}(z) $ is a metric of a unit
$(n-2)$-sphere. Thus, the spacetime is spherically symmetric and 
the metric reduces to the Ellis-Bronnikov spacetime (\ref{EB}). 
This completes the proof of Theorem~\ref{th:uni}.

\bigskip\noindent{\it Remarks.}
A comparison with \cite{Rogatko:2018smj} is in order and three points deserve particular attention. 
First, the argument leading to~(\ref{uniqueness:MD}) shows that the expression under the square root
in equation~(21) of that reference must be strictly positive. 
This implies a strict inequality in the opposite direction to equation~(24) therein.
Second, the vanishing of the ADM mass of the conformally rescaled metric, asserted immediately
after equation~(27) of that reference, requires further justification. In the four-dimensional proof
of~\cite{Yazadjiev:2017twg}, the counterpart of the bound~(\ref{uniqueness:condphi}) plays a crucial role in establishing this property.  Third, the uniqueness result extends to the full Ellis-Bronnikov family~(\ref{EB}), including solutions
with nonvanishing ADM mass. The ultrastatic solution~\cite{Torii:2013xba} identified in~\cite{Rogatko:2018smj} 
corresponds to the special case $\beta=0$.

\bigskip 
The present uniqueness theorem is consistent with the existence of the five-dimensional wormring solution, 
as we discussed in section~\ref{sec:infinitenonuni}.
An important feature of our proof is that we have not assumed the absence of critical points $D_i \phi=0$ of the scalar field. In particular, the construction of the auxiliary tensor $H_{ij}$ does not require division by $(Du)^2$.
Specifically, the interior of the wormring contains
the level set $u=\pi$, where the auxiliary tensor $H_{ij}$ and the current entering the divergence
identity are not regular. This singular behavior is associated only with the
auxiliary quantities and does not represent a curvature singularity of the original spacetime.
Consequently, the divergence identity (\ref{divJ}) cannot be
integrated over the entire spatial hypersurface
without accounting for the contribution from this level set. 

Another important remark of the above proof is that it makes no reference to the wormhole throat. In particular, neither its topology nor its minimality enters the argument. 
Indeed,  our wormring solution may admit a throat of $S^3$ topology  for certain values of the parameters, 
despite the absence of spherical symmetry. 
The rigidity established by the present theorem concerns the spherical symmetry of the entire spacetime. 
Even when the wormring and the Ellis-Bronnikov wormhole admit throats of the same topology,
their spatial slices have different second homology groups.

\subsection{Target-space interpretation of the rigidity inequality}
\label{sec:target}

The quantity $\ma D$ defined in (\ref{rigidityD}) involves
both the difference between the asymptotic values of the
scalar field and the relative redshift between the two
ends.
Its geometric significance becomes transparent upon
recasting the dimensionally reduced field equations
(\ref{uniqueness:eq}) in terms of a nonlinear sigma model.

Specifically, the field equations (\ref{uniqueness:eq})
follow from the $(n-1)$-dimensional Lagrangian
\begin{align}
\label{Lsigma}
\ma L_{n-1}={}^{(h)\!}R-\frac12 G_{AB}D_i\Phi^A D^i\Phi^B \,,
\end{align}
where $\Phi^A=(\ln V,\phi)$ and the target space is a
two-dimensional Minkowski space endowed with the metric
\begin{align}
\label{targetmetric}
\D s_{\rm T}^2
=G_{AB}\D\Phi^A\D\Phi^B
=\frac{2(n-2)}{n-3}(\D\ln V)^2-(\D\phi)^2 \,.
\end{align}
The functional dependence (\ref{lnV}) implies that the
image of the spatial manifold $\Sigma$ under the map
$\Phi$ lies along a straight line in the target space.
Furthermore, the condition $C>0$ established above
ensures that this line is timelike.
Indeed, along this trajectory, we have
\begin{align}
\label{targetproper}
\D s_{\rm T}^2 =-2C(\D\phi)^2 =-\frac{2(n-2)}{n-3}(\D u)^2 \,.
\end{align}
Denoting by $\Delta\tau$ the proper time along the
target-space geodesic between the two asymptotic ends,
we thus obtain
\begin{align}
\label{targetD}
\ma D=\sqrt{\frac{n-3}{2(n-2)}} \Delta\tau \,.
\end{align}
The quantity $\ma D$ therefore measures the normalized proper time along the target-space geodesic.

In this geometric language, the rigidity inequality
(\ref{rigidity}) translates into a sharp lower bound on the proper time 
\begin{align}
\label{targetbound}
\Delta\tau\geq\pi\sqrt{\frac{2(n-2)}{n-3}} \,,
\end{align}
with equality if and only if the spacetime belongs to the Ellis-Bronnikov family.
Interestingly, the right-hand side of (\ref{targetbound}) coincides precisely with the geodesic length in the scalar target space obtained for asymptotically flat Euclidean wormholes in $d(=n-1)$ dimensions under the assumption of spherical symmetry~\cite{Maldacena:2026jqd}. 
Our result establishes that this value provides a universal lower bound within the class of wormholes
considered here, without any a priori assumption of spherical symmetry. 
In particular, for $n=5$, the Ellis-Bronnikov wormhole and the wormring give $\Delta\tau=\sqrt{3}\pi$ and
$\Delta\tau=2\pi$, respectively.

It would be interesting to explore the implications of the inequality (\ref{targetbound}) for the imaginary
distance bound and its connection to the axion weak gravity conjecture discussed in~\cite{Maldacena:2026jqd}.


\section{Alternative coordinate systems and toric geometry}
\label{sec:coordinates}

In this appendix, 
we introduce several alternative coordinate systems that shed light on different aspects of the wormring geometry.
The first is a more symmetric form, for which the $S^2\times S^2 $ structure is clear. 
The second is adapted to the scalar field and makes the topology of its level sets manifest. 
The third is the canonical Weyl-Papapetrou coordinate system, which reveals the two-sheeted structure of
the orbit space.

\subsection{Inverted coordinates}

To make contact with a more familiar metric form in the literature, we introduce a coordinate
$\ti y=1/y$ and consider the $\ti y>1 $ region, for which 
${\rm arctan}[1/(\mu \ti y)]=\pi/2-{\rm arctan} (\mu  \ti y)$. 
The solution then takes the form
\begin{align}
\label{metrictilde}
\D s^2
={}&-e^{-2\alpha \ti U(x,\ti y)}\D t^2+e^{\alpha \ti U(x,\ti y)}\D s_4^2 \,, 
\qquad 
\phi=\sqrt{4+3\alpha^2 } \ti U(x, \ti y) \,, 
\end{align}
with 
\begin{align}
\label{}
\D s_4^2=&\,
\frac{r_0^2}{(x-\ti y)^2}
\Bigg[(1+\mu^2\ti y^2)\left(\frac{\D x^2}{1-x^2}+(1-x^2)\D\phi_1^2
\right)+(1+\mu^2x^2)\left(\frac{\D\ti y^2}{\ti y^2-1}+(\ti y^2-1)\D\phi_2^2
\right)
\Bigg]\,,  
\end{align}
where
\begin{align}
\label{}
\ti U(x,\ti y)=\left\{
\begin{array}{cc}
\arctan(\mu\ti y)-\arctan(\mu x) \,,& (\ti y >1) \\
\pi +\arctan (\mu \ti y)-\arctan (\mu x)\,,  & (\ti y<-1) \,.  
\end{array}
\right.
\end{align}
In the limit $\mu\to0$, the metric in this coordinate patch reduces
to the Minkowski metric, with its constant-time slices
expressed in ring coordinates [see (\ref{ringbase})]~\cite{Emparan:2006mm}.

Although the metric (\ref{metrictilde}) exhibits a more symmetric dependence on $x$ and $\ti y$, 
this comes at the expense of requiring two coordinate patches to cover
the spacetime across $\ti y=\pm\infty$, since 
the principal branch of $\arctan(\mu\ti y)$ cannot be continued smoothly across $\ti y=\pm\infty$.
We therefore retain the original coordinates in (\ref{base}), which provide a single coordinate description
of the entire spacetime.

\subsection{Scalar adapted coordinates}
\label{sec:scalaradapeted}

We introduce
\begin{align}
\label{XYcoordinates}
X=\frac{\mu^2x+y}{\mu(1-xy)}\,, \qquad 
Y= \frac{x-y}{1-xy } \,. 
\end{align}
In terms of these coordinates, he function $U$ depends only on
$X$ as $U(x,y) \to \hat U(X)$, where 
\begin{align}
\label{Uhat}
\hat U(X)= \frac{\pi}{2}-\arctan X \,.
\end{align}
Thus, $X$ may be regarded as a coordinate parametrizing the level sets of the scalar field.

Defining
\begin{align}
\label{Xinu}
\Xi=
\sqrt{(X-\nu Y)^2+(1+\nu^2)(1-Y^2)}\,,
\qquad 
\nu
=\frac{\mu^2-1}{2\mu}\,, 
\end{align}
the wormring solution takes the form
\begin{align}
\label{metricXY}
\D s^2
=-e^{-2\alpha\hat U}\D t^2+e^{\alpha\hat U}\D s_4^2\,, \qquad 
\phi= \sqrt{4+3\alpha^2}\,\hat U\,, 
\end{align}
where
\begin{align}
\label{baseXY}
\D s_4^2=\mu r_0^2
\Bigg[\frac{1}{2\Xi}\left(\D X^2+\frac{1+X^2}{1-Y^2}\D Y^2\right)
+(\Xi-XY+\nu)\D\phi_1^2
+(\Xi+XY-\nu)\D\phi_2^2
\Bigg]\,. 
\end{align}
The coordinate range is
\begin{align}
\label{XYrange}
-\infty<X<\infty\,, \qquad -1\leq Y\le 1\,.
\end{align}
The inverse transformation is given by 
\begin{align}
\label{XYinverse}
x=\frac{X+Y/\mu}{\Xi+\sqrt{1+\nu^2}}\,, \qquad 
y=\frac{X-\mu Y}{\Xi+\sqrt{1+\nu^2}}\,, \qquad 
\sqrt{1+\nu^2}
=\frac{1+\mu^2}{2\mu}\,. 
\end{align}
The coordinates become degenerate ($\Xi=0$) at
\begin{align}
\label{nutsXY}
(X,Y)=(\nu,1),
\qquad
(X,Y)= (-\nu,-1),
\end{align}
which correspond, respectively, to the regular fixed points 
$(x,y)=(1,-1)$, $(-1,1)$ of the ${\rm U}(1)^2$ action.
At the self-dual point $\mu=1$ ($\nu=0$), both fixed
points lie on the same level set $X=0$.

This representation also makes manifest a discrete symmetry (\ref{discretesym}) of the
solution, which amounts to 
\begin{align}
\label{muduality}
\mu \to \frac{1}{\mu}\,, \qquad 
r_0\to \mu r_0\,, \qquad \nu\to-\nu,
\qquad
X\to  X\,, \qquad Y\to -Y\,, \qquad 
\phi_1 \leftrightarrow \phi_2 \,. 
\end{align}

The axis structure is also particularly simple in these coordinates.
On the upper boundary $Y=1$, one finds
\begin{align}
\partial/\partial \phi_1=0~~\textrm{for}~~
X>\nu\,,
\qquad 
\partial/\partial \phi_2=0~~\textrm{for}~~
X<\nu\,,
\end{align}
whereas on the lower boundary $Y=-1$,
\begin{align}
\partial/\partial \phi_1=0~~\textrm{for}~~
X<-\nu\,, \qquad 
\partial/\partial \phi_2=0~~\textrm{for}~~
X>-\nu \,. 
\end{align}
It follows that the topology of a constant-$X$ hypersurface depends on
the value of $X$.
For $|X|>|\nu|$, different circles shrink at the two ends of the interval
$-1\le Y\le1$, and the corresponding three-dimensional level surface has topology $S^3$.
For $|X|<|\nu|$, the same circle shrinks at both ends, and the level surface has
topology $S^1\times S^2$.
At $X=\pm\nu$ and $\mu\ne 1$, the level surface passes through one of the fixed
points in (\ref{nutsXY}), and its topology changes.
Thus, the scalar-field level sets interpolate between spherical and
ring-like topologies.

\subsection{Weyl-Papapetrou coordinates}

Since the metric and the massless scalar are static and ${\rm U}(1)^2 $ symmetric, 
it belongs to the (nonvacuum) Weyl class. 
We can thus introduce the canonical Weyl-Papapetrou coordinates
\begin{align}
\label{Weylcoordinates}
\rho
&=\frac{r_0^2}{(1-xy)^2}
\sqrt{(1-x^2)(1+\mu^2x^2)(1-y^2)(\mu^2+y^2)}\,, \qquad 
z
=\frac{r_0^2(x-y)(\mu^2x+y)}{(1-xy)^2}\,. 
\end{align}
Equivalently, 
\begin{align}
\label{WeylXY}
\rho=\sigma\sqrt{(X^2+1)(1-Y^2)}\,, \qquad 
z=\sigma XY\,, \qquad 
\sigma= \mu r_0^2 \,. 
\end{align}
These are oblate spheroidal coordinates on the Weyl half-plane.
They satisfy
\begin{align}
\label{complexWeyl}
\left[\sigma(X\mp iY)\right]^2=\rho^2+(z\mp i\sigma)^2 \,. 
\end{align}
Consequently, recovering $(X,Y)$ from $(\rho,z)$ requires a choice of
branches of the square roots in (\ref{complexWeyl}).

Indeed, the Weyl map is invariant under
\begin{align}
\label{Weyldoublecover}
(X,Y)\to  (-X,-Y) \,, 
\end{align}
or, equivalently,
\begin{align}
\rho(-x,-y)=\rho(x,y) \,, \qquad 
z(-x,-y)= z(x,y)\,.
\end{align}
The Weyl half-plane therefore does not provide a one-to-one global
coordinate system for the complete wormring spacetime.
Rather, the full orbit space is represented by two sheets of the
Weyl half-plane, exchanged by (\ref{Weyldoublecover}).
A convenient branch cut may be chosen along
\begin{align}
\label{Weylcut}
z=0\,, \qquad 0\le \rho\le \sigma \,. 
\end{align}
Its outer endpoint $(\rho,z)=(\sigma ,0)$ 
corresponds to $(X,Y)=(0,0)$. 

The need for two Weyl sheets is a feature of the coordinate map and
does not signal a curvature singularity of the wormring.
Indeed, the metric (\ref{baseXY}) is smooth and nondegenerate at
$X=Y=0$.
This is different from the four-dimensional ring-wormhole geometries \cite{Gibbons:2017jzk} in which the rim of
the branch disk itself carries a distributional curvature singularity.
For this reason, we use the $(x,y)$ coordinates as the global
description of the wormring and regard the Weyl-Papapetrou
coordinates only as an auxiliary representation of its orbit-space
and axis structure.

\subsection{Toric K\"ahler compactification}
\label{sec:toric}

The invariant $\ma I$ introduced in (\ref{invariantI}) admits a geometric interpretation in terms of the toric
K\"ahler structure of a conformal compactification of the base space.

To see this concretely, let us consider the following conformal transformation 
$\D \hat s_4^2=\sin ^2U \D s_4^2$ of the base space metric (\ref{base}). 
The resulting metric takes the form 
\begin{align}
\label{}
\D \hat s_4^2=\sigma\left[\frac 1{\mu^{-1}+\mu x^2 }\left(\frac{\D x^2}{1-x^2}+(1-x^2)\D \phi_1^2\right)
+\frac {1}{\mu+\mu^{-1} y^2}\left(\frac{\D y^2}{1-y^2}+(1-y^2)\D \phi_2^2\right)\right] \,,
\end{align}
where $\sigma\equiv \mu r_0^2 $  is a constant inert  under the discrete transformation (\ref{discretesym}). 
This metric extends smoothly across the two punctures $p_\pm$ and defines a direct product of two axisymmetric
metrics on $S^2$. 
Since each oriented two-dimensional Riemannian manifold is K\"ahler, the compactified base space is a toric
K\"ahler manifold diffeomorphic to $S^2\times S^2$.

The toric structure of this K\"ahler manifold
(see, e.g., \cite{Abreu:2000}) becomes manifest upon
introducing the moment map coordinates
\begin{align}
\label{momentmap}
P_1&=\sigma\left[\arctan\mu+\arctan(\mu x)\right]\,,
\qquad
P_2=\sigma\left[\arctan(1/\mu)+\arctan(y/\mu)\right]\,.
\end{align}
With a suitable choice of orientation, the K\"ahler form
is given by
\begin{align}
\label{kahlerform}
\hat\omega
=\D P_1\we\D\phi_1+\D P_2\we\D\phi_2\,,
\qquad
\hat D_i\hat\omega_{jk}=0\,.
\end{align}
The image of the moment map is the rectangle
$[0,L_1]\times[0,L_2]$ with side lengths
\begin{align}
\label{momentlength}
L_1=2\sigma\arctan\mu\,,
\qquad
L_2=2\sigma\arctan(1/\mu)\,.
\end{align}
The moment map preserves the relative positions of
the four corners of the coordinate domain (\ref{domain}).

Interestingly, the scalar potential $U$ is an affine 
function of the moment map coordinates
\begin{align}
\label{momentU}
U=\pi-\sigma^{-1}(P_1+P_2)\,.
\end{align}
In particular, the diagonal $\mathrm{U}(1)$ action
generated by
$\xi_{\rm diag}=\partial/\partial{\phi_1}+\partial/\partial{\phi_2}$
satisfies
\begin{align}
\iota_{\xi_{\rm diag}}\hat\omega=\sigma\D U\,.
\end{align}
The topology of the scalar-field level sets discussed
in appendix~\ref{sec:scalaradapeted} can therefore be
read off directly from the intersections of the moment
polytope with straight lines of slope $-1$.

The K\"ahler areas of the two sphere factors are
\begin{align}
\label{kahlerareas}
\ma A_1=4\pi\sigma  \arctan\mu\,,
\qquad
\ma A_2=4\pi\sigma  \arctan(1/\mu)\,.
\end{align}
Their sum is fixed by the ADM mass and scalar charge at
one asymptotic end as 
\begin{align}
\ma A_1+\ma A_2=2\pi^2\sigma  =\frac{2\pi}{3}G_5 \sqrt{Q_+^2 -3 M_+^2} \,.
\end{align}
The relative distribution of the two areas, however, remains unconstrained by these charges and is measured
precisely by the invariant (\ref{invariantI})
\begin{align}
\label{kahlerinvariant}
\ma I=\frac{|\ma A_1-\ma A_2|}{\ma A_1+\ma A_2}=\frac{|L_1-L_2|}{L_1+L_2}\,.
\end{align}
The side lengths of the rectangular moment polytope thus offer a new geometric perspective on the role of $\ma I$.
The discrete symmetry (\ref{discretesym}) interchanges
the two K\"ahler areas, while the self-dual point $\mu=1$
corresponds to a square moment polytope.

\begin{figure}[htbp]
\centering
\begin{tikzpicture}[x=1.17cm,y=1.17cm,line join=round,font=\small]
\newcommand{\cornerdots}[2]{
 \draw[ink,line width=.85pt]
 (-#1,#2) -- (#1,#2) -- (#1,-#2);

 \draw[ink,->,>=stealth,line width=.85pt]
 (-#1,-#2) -- ({#1+.55},-#2)
 node[right=2pt] {$P_1$};

 \draw[ink,->,>=stealth,line width=.85pt]
 (-#1,-#2) -- (-#1,{#2+.55})
 node[above=2pt] {$P_2$};

 \draw[ink,fill=white,line width=.9pt]
 (#1,#2) circle (2.1pt)
 node[above right=2pt] {$p_+$};

 \draw[ink,fill=white,line width=.9pt]
 (-#1,-#2) circle (2.1pt)
 node[below left=2pt] {$p_-$};

 \fill[warm] (#1,-#2) circle (2.2pt)
 node[below=3pt] {$q_1$};

 \fill[warm] (-#1,#2) circle (2.2pt)
 node[left=3pt] {$q_2$};
}
\begin{scope}
 \fill[cool!8] (-2,-1) rectangle (2,1);
 \fill[sea!14] (-2,1) -- (0,1) -- (2,-1) -- (0,-1) -- cycle;
 \draw[warm,dashed,line width=.8pt]
 (-2,1)--(0,-1) (0,1)--(2,-1);
 \cornerdots{2}{1}
 \node[sea] at (0,0) {$S^1\times S^2$};
 \node[cool] at (1.39,.38) {$S^3$};
 \node[cool] at (-1.39,-.38) {$S^3$};
 \node[ink] at (0,-2.25)
 {$(a)\quad \mu=\sqrt{3}\,,\quad \ma I=1/3$};
\end{scope}
\begin{scope}[shift={(6,0)}]
 \fill[cool!8] (-1.5,-1.5) rectangle (1.5,1.5);
 \draw[warm,dashed,line width=.8pt]
 (-1.5,1.5)--(1.5,-1.5);
 \cornerdots{1.5}{1.5}
 \node[cool] at (.61,.61) {$S^3$};
 \node[cool] at (-.61,-.61) {$S^3$};
 \node[ink] at (0,-2.25)
 {$(b)\quad \mu=1\,,\quad \ma I=0$};
\end{scope}
\end{tikzpicture}
\caption{
Moment polytopes of the conformally compactified base
space for (a) $\mu=\sqrt{3}$ and (b) $\mu=1$ at fixed
$\sigma=\mu r_0^2$.
The open circles represent the two punctures $p_\pm$
corresponding to the asymptotically flat ends,
while the filled circles denote the critical points
$q_1$ and $q_2$ of the scalar field.
The dashed lines represent the critical levels
$P_1+P_2=L_1$ and $P_1+P_2=L_2$.
The shaded regions indicate the topology of the
regular level sets of the scalar field.
At the self-dual point $\mu=1$, the two critical levels
coincide and the region of ringlike level sets disappears.
}
\label{fig:momentim}
\end{figure}
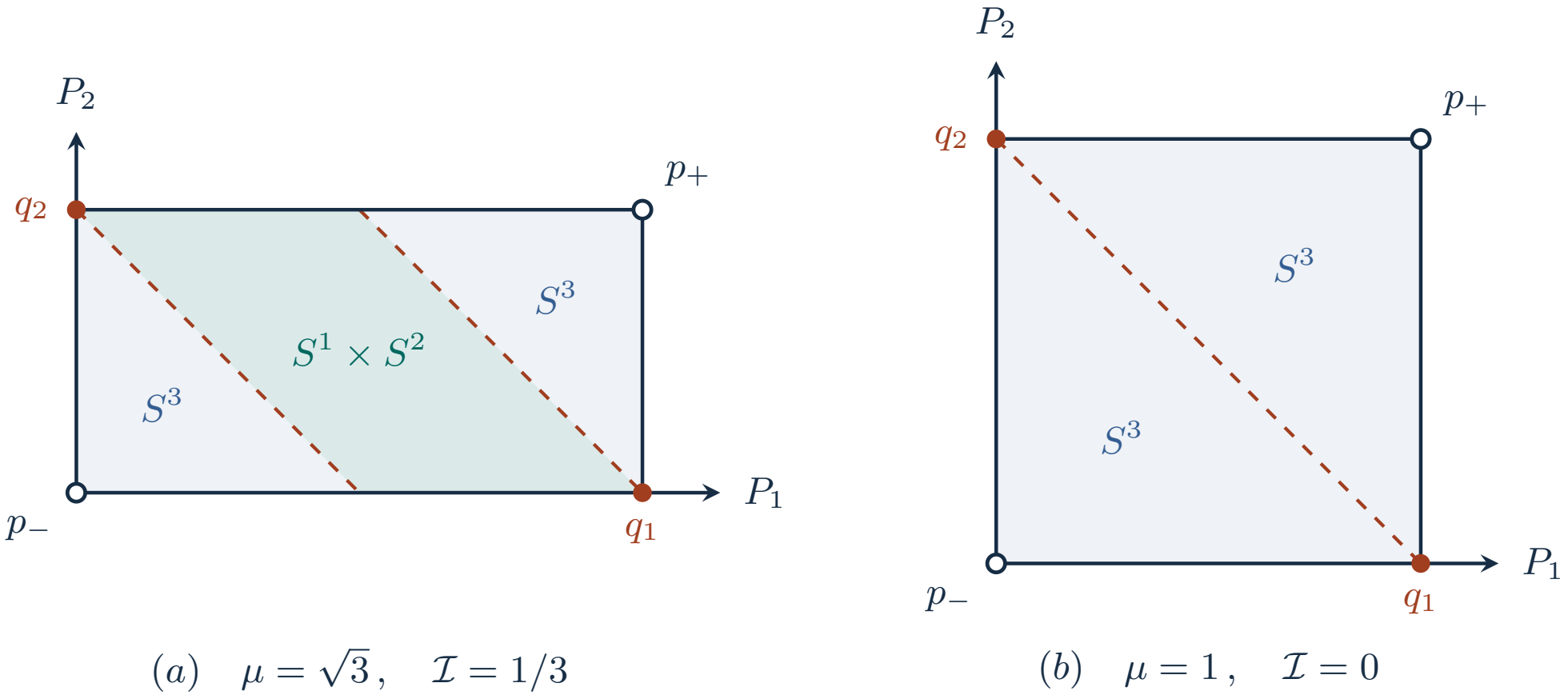

Figure~\ref{fig:momentim} illustrates the moment polytopes
for two representative values of $\mu$ at fixed $\sigma$.
The invariant $\ma I$ also measures the fraction of the
total range of the scalar field for which its regular
level sets have topology $S^1\times S^2$.
At the self-dual point $\mu=1$, all regular
level sets of the scalar field have topology $S^3$, as shown in figure~\ref{fig:momentim}.
Nevertheless, the spacetime can accommodate two
distinct stable ringlike throats, as illustrated
in figure~\ref{jp:profiles}.

The continuous nonuniqueness of wormrings at fixed
asymptotic charges thus manifests itself as a continuous
freedom in the K\"ahler class of the compactified base space.

\section{Ellis-Gibbons limits}
\label{app:EGlimit}

In the $n$-dimensional Einstein-phantom-scalar system, the static and
spherically symmetric solutions are not restricted to the
Ellis-Bronnikov family.  Rather, they fall into three distinct
classes: the Fisher class~\cite{Fisher:1948yn}, the Ellis-Gibbons class~\cite{Gibbons:2003yj}, and the Ellis-Bronnikov class~\cite{Martinez:2020hjm}.
Only the Fisher class admits a parameter range corresponding to a
non-phantom scalar field, whereas the Ellis-Gibbons and
Ellis-Bronnikov classes are intrinsic to the phantom sector.
The Fisher and Ellis-Gibbons classes are singular throughout their entire parameter ranges.  
In particular, even when scalar curvature invariants remain finite, parallelly propagated curvature singularities
may occur~\cite{Martinez:2020hjm}.
Among these three classes, only the Ellis-Bronnikov solution describes
a regular two-ended asymptotically flat wormhole.

The three classes can also be distinguished from the reduced Einstein-frame equations.
For the static metric written in the form used in 
section~\ref{sec:uniqueness}, the Ricci tensor of the $(n-1)$-dimensional
Riemannian metric takes the form $R_{ij}\propto D_i\phi D_j\phi$, see  (\ref{uniqueness:eq2}). 
The Fisher, Ellis-Gibbons, and Ellis-Bronnikov branches correspond,
respectively, to positive, vanishing, and negative values of the
Ricci eigenvalue along the scalar-gradient direction. 
The Ellis-Gibbons branch is therefore characterized by the degenerate
case $R_{ij}=0$.  In this case, the reduced Einstein-frame metric is Ricci-flat, while the
remaining scalar equation reduces to the Laplace equation. 
Focusing on the $n=5$ case with a flat base,
the Ellis-Gibbons class therefore has the following  multiple generalization~\cite{Martinez:2020hjm,Gibbons:2003yj}
\begin{align}
\label{EG5}
\D s^2=-e^{-2 H}\D t^2+e^H \D s_{\mathbb E^4} ^2 \,, \qquad 
\phi=\pm \sqrt 3 H \,, \qquad 
\Delta_{\mathbb E^4}H=0 \,.  
\end{align}

We now show that the wormring solution (\ref{wormring}) admits two
different scaling limits belonging to the Ellis-Gibbons class.

\subsection{Ring-source Ellis-Gibbons limit}
\label{sec:ringEGlimit}

The first limit corresponds to 
\begin{align}
\label{EGlimit1}
\mu\to 0\,, \qquad |\alpha|\to \infty \,, \qquad 
\mu_1 \equiv \alpha \mu ~\textrm{: fixed} \,. 
\end{align}
To take this limit, we work in the coordinate patch (\ref{metrictilde}).  
We find the base space reduces to the flat space in the ring coordinates
\begin{align}
\label{ringbase}
\D s_{\mathbb E^4}^2= \frac{r_0^2}{(x-\ti y)^2}\left[\frac{\D x^2}{1-x^2}+(1-x^2)\D \phi_1^2
+\frac{\D \ti y^2}{\ti y^2-1}+(\ti y^2-1)\D \phi_2^2\right]\,, 
\end{align}
whereas 
\begin{align}
\label{}
\alpha \ti U(x,\ti y) \to \mu_1 (\ti y-x) \equiv H_1\,, \qquad 
\phi\to  \sqrt{3}\,{\rm sgn}(\alpha)\,H_1 \,.
\end{align} 
Changing  the coordinates~\cite{Emparan:2006mm}
\begin{align}
\label{}
R_1=\frac{r_0\sqrt{1-x^2}}{\ti y-x}\,, \qquad 
R_2=\frac{r_0\sqrt{\ti y^2-1}}{\ti y-x}  \,, 
\end{align}
we have $\D s_{\mathbb E^4}^2 =\sum_{i=1}^2(\D R_i^2+R_i^2 \D \phi_i^2)$ 
with 
\begin{align}
\label{}
H_1=\frac{2\mu_1 r_0^2}{\sqrt{[R_1^2+(R_2-r_0)^2][R_1^2+(R_2+r_0)^2]}}\,. 
\end{align}
Thus,  $H_1$ satisfies the harmonic equation on the flat base space (\ref{ringbase})
with the ring-shaped distributional source. 
Thus, this limiting spacetime falls into the Ellis-Gibbons class (\ref{EG5}). 
It should be emphasized that this limit does not preserve the original
two-ended wormhole structure.
Indeed, the relative normalization of the lapse at the two
asymptotically flat ends behaves exponentially as
$e^{-\pi\alpha}$.
Hence, when $|\alpha|\to\infty$, only one asymptotically flat end is
retained in this scaling limit.
The ring-source Ellis-Gibbons geometry should therefore be regarded
as a one-ended, or pointed, limit of the original wormring spacetime.

It is also worth noting that the ring-source Ellis-Gibbons solution is singular.
For $\mu_1<0$, the Ricci scalar diverges at the ring. The case $\mu_1>0$ is more subtle, since the Ricci
scalar tends to zero as the ring is approached. To examine this case, consider an ingoing radial null
geodesic on the totally geodesic submanifold $R_1=0$, with $R_2>r_0$ and constant $\phi_2$.
Its affinely parametrized tangent vector is given by
\begin{align}
k^\mu=e^{2H_1}\left(\frac{\partial}{\partial t}\right)^\mu
-e^{H_1/2}\left(\frac{\partial}{\partial R_2}\right)^\mu \,.
\end{align}
A direct computation yields
\begin{align}
R_{\mu\nu}k^\mu k^\nu
=-\frac{24r_0^4 R_2^2\mu_1^2}{(R_2^2-r_0^2)^4}
\exp\left(\frac{2r_0^2\mu_1}{R_2^2-r_0^2}\right) \,.
\end{align}
This quantity diverges as $R_2\to r_0+$, which occurs at a finite value of the affine parameter.
The ring therefore constitutes a parallelly propagated (p.p.) curvature singularity.

\subsection{Point-source Ellis-Gibbons limit}
\label{sec:pointEGlimit}

A second, qualitatively different scaling limit is obtained by
shrinking the overall length scale while simultaneously increasing the
scalar-asymmetry parameter 
\begin{align}
\label{EGlimit2}
r_0\to0 \,,
\qquad
|\alpha|\to\infty \,,
\qquad
m_{\rm EG}\equiv\alpha r_0^2
\quad\textrm{fixed}\,. 
\end{align}

To take this limit, we first change coordinates $(x,y)$ to 
$(\rho,\theta)$ by
\begin{align}
\label{EGpoint:xytorhotheta}
x=1-\frac{2r_0^2(1+\mu^2)\cos^2\theta}{\rho^2}\,, \qquad 
y=1-\frac{2r_0^2(1+\mu^2)\sin^2\theta}{\rho^2}\,. 
\end{align}
This is the leading part of the asymptotic transformation (\ref{rtheta}).
Then, the base space metric reduces to a flat space written in terms of the 
spherical coordinates 
\begin{align}
\label{}
\D s_{\mathbb E^4}^2=\D \rho^2+\rho^2 \left(\D \theta^2+\cos^2\theta \D \phi_1^2+\sin^2\theta \D \phi_2^2 \right)\,, 
\end{align}
and 
\begin{align}
\label{}
\alpha U \to \frac{2\mu m_{\rm EG}}{\rho^2} \equiv H_2 \,, \qquad 
\phi \to \sqrt{3}\,{\rm sgn}(\alpha)\,H_2 .
\end{align}
Obviously, $H_2$ is a harmonic function with a point source at the origin. 
Thus, the limit (\ref{EGlimit2}) also brings the solution into the Ellis-Gibbons class (\ref{EG5}). 
In contrast with the first limit, the ring source collapses to the 
origin and the ${\rm SO}(4)$ spherical symmetry is restored. 
For $m_{\rm EG}>0$, the minimal hypersurface exists at $\rho=\sqrt{2\mu m_{\rm EG}}$.
In this point source case, $\rho=0$ corresponds to the curvature singularity for 
$m_{\rm EG}<0$, whereas it corresponds to the p.p. curvature singularity for $m_{\rm EG}>0$~\cite{Martinez:2020hjm}.

Both limits can be understood directly from the asymptotic charges.
At the one asymptotic end, the lapse and scalar field behave as
\begin{align}
\label{}
V=1-\frac{2\alpha\mu r_0^2}{\rho^2} +O(\rho^{-4})\,, 
\qquad 
\phi=\frac{2\mu r_0^2\sqrt{4+3\alpha^2}}{\rho^2}+O(\rho^{-4}).
\end{align}
Therefore, in either Ellis-Gibbons scaling limit,
\begin{align}
\label{}
\frac{q_+^2}{m_+^2} \to 3\,,
\end{align}
where $m_+$ and $q_+$ denote the corresponding asymptotic mass and
scalar-charge coefficients [see (\ref{BCn})].
Thus, the strict inequality $m_+^2<q_+^2/3$ 
satisfied by the regular wormring and Ellis-Bronnikov wormhole is saturated in the limit.
Equivalently, the nonzero eigenvalue of the reduced Ricci tensor tends to zero.
This explains why the limiting geometries belong to the
Ellis-Gibbons branch rather than to the regular Ellis-Bronnikov branch.



\begin{thebibliography}{99}


\bibitem{Friedman:1993ty}
J.~L.~Friedman, K.~Schleich and D.~M.~Witt,
Phys. Rev. Lett. \textbf{71}, 1486-1489 (1993)
[erratum: Phys. Rev. Lett. \textbf{75}, 1872 (1995)]
doi:10.1103/PhysRevLett.71.1486
[arXiv:gr-qc/9305017 [gr-qc]].

\bibitem{Galloway}
 G.~J.~Galloway, 
Class. Quant. Grav. {\bf 12}, L99 (1995).
doi:10.1088/0264-9381/12/10/002

\bibitem{Galloway:1999bp}
G.~J.~Galloway, K.~Schleich, D.~M.~Witt and E.~Woolgar,
Phys. Rev. D \textbf{60}, 104039 (1999)
doi:10.1103/PhysRevD.60.104039
[arXiv:gr-qc/9902061 [gr-qc]].

\bibitem{Chrusciel:1994tr}
P.~T.~Chrusciel and R.~M.~Wald,
Class. Quant. Grav. \textbf{11}, L147-L152 (1994)
doi:10.1088/0264-9381/11/12/001
[arXiv:gr-qc/9410004 [gr-qc]].

\bibitem{Emparan:2001wn}
R.~Emparan and H.~S.~Reall,
Phys. Rev. Lett. \textbf{88}, 101101 (2002)
doi:10.1103/PhysRevLett.88.101101
[arXiv:hep-th/0110260 [hep-th]].


\bibitem{Myers:1986un}
R.~C.~Myers and M.~J.~Perry,
Annals Phys. \textbf{172}, 304 (1986)
doi:10.1016/0003-4916(86)90186-7

\bibitem{Chrusciel:2009ibn}
P.~T.~Chrusciel, G.~J.~Galloway and D.~Solis,
Annales Henri Poincare \textbf{10}, 893-912 (2009)
doi:10.1007/s00023-009-0005-z
[arXiv:0808.3233 [gr-qc]].

%




\bibitem{Morris:1988tu}
M.~S.~Morris, K.~S.~Thorne and U.~Yurtsever,
Phys. Rev. Lett. \textbf{61}, 1446-1449 (1988)
doi:10.1103/PhysRevLett.61.1446

\bibitem{Ellis:1973yv}
H.~G.~Ellis,
J. Math. Phys. \textbf{14}, 104-118 (1973)
doi:10.1063/1.1666161

\bibitem{Bronnikov:1973fh}
K.~A.~Bronnikov,
Acta Phys. Polon. B \textbf{4}, 251-266 (1973)



\bibitem{Yazadjiev:2017twg}
S.~Yazadjiev,
Phys. Rev. D \textbf{96}, no.4, 044045 (2017)
doi:10.1103/PhysRevD.96.044045
[arXiv:1707.03654 [gr-qc]].

\bibitem{Dzhunushaliev:2013jja}
V.~Dzhunushaliev, V.~Folomeev, B.~Kleihaus, J.~Kunz and E.~Radu,
Phys. Rev. D \textbf{88}, 124028 (2013)
doi:10.1103/PhysRevD.88.124028
[arXiv:1309.2448 [gr-qc]].



\bibitem{Clement:1998yt}
G.~Clement,
[arXiv:gr-qc/9810075 [gr-qc]].

\bibitem{Gibbons:2016bok}
G.~W.~Gibbons and M.~S.~Volkov,
Phys. Lett. B \textbf{760}, 324-328 (2016)
doi:10.1016/j.physletb.2016.07.012
[arXiv:1606.04879 [hep-th]].


\bibitem{Gibbons:2017jzk}
G.~W.~Gibbons and M.~S.~Volkov,
JCAP \textbf{05}, 039 (2017)
doi:10.1088/1475-7516/2017/05/039
[arXiv:1701.05533 [hep-th]].

\bibitem{Frolov:2023res}
V.~P.~Frolov, P.~Krtous and A.~Zelnikov,
Phys. Rev. D \textbf{108}, no.2, 024034 (2023)
doi:10.1103/PhysRevD.108.024034
[arXiv:2305.03887 [hep-th]].


\bibitem{Gonzalez-Diaz:1996iea}
P.~F.~Gonzalez-Diaz,
Phys. Rev. D \textbf{54}, 6122-6131 (1996)
doi:10.1103/PhysRevD.54.6122
[arXiv:gr-qc/9608059 [gr-qc]].

\bibitem{Dzhunushaliev:2019qze}
V.~Dzhunushaliev, V.~Folomeev, B.~Kleihaus and J.~Kunz,
Phys. Rev. D \textbf{99}, no.4, 044031 (2019)
doi:10.1103/PhysRevD.99.044031
[arXiv:1901.07545 [gr-qc]].

\bibitem{Dzhunushaliev:2019hfl}
V.~Dzhunushaliev, V.~Folomeev, B.~Kleihaus and J.~Kunz,
Phys. Rev. D \textbf{100}, no.8, 084008 (2019)
doi:10.1103/PhysRevD.100.084008
[arXiv:1905.00296 [gr-qc]].


\bibitem{Dzhunushaliev:2013iia}
V.~Dzhunushaliev and V.~Folomeev,
Mod. Phys. Lett. A \textbf{29}, 1450025 (2014)
doi:10.1142/S0217732314500254
[arXiv:1309.1320 [gr-qc]].




\bibitem{Nozawa:2023aep}
M.~Nozawa and T.~Torii,
Phys. Rev. D \textbf{108}, no.6, 064036 (2023)
doi:10.1103/PhysRevD.108.064036
[arXiv:2306.15198 [gr-qc]].


\bibitem{Emparan:2004wy}
R.~Emparan,
JHEP \textbf{03}, 064 (2004)
doi:10.1088/1126-6708/2004/03/064
[arXiv:hep-th/0402149 [hep-th]].




\bibitem{Kleihaus:2019wck}
B.~Kleihaus, J.~Kunz and E.~Radu,
Phys. Lett. B \textbf{797}, 134892 (2019)
doi:10.1016/j.physletb.2019.134892
[arXiv:1906.06372 [gr-qc]].



\bibitem{Torii:2013xba}
T.~Torii and H.~a.~Shinkai,
Phys. Rev. D \textbf{88}, 064027 (2013)
doi:10.1103/PhysRevD.88.064027
[arXiv:1309.2058 [gr-qc]].



\bibitem{Martinez:2020hjm}
C.~Martinez and M.~Nozawa,
Phys. Rev. D \textbf{103}, no.2, 024003 (2021)
doi:10.1103/PhysRevD.103.024003
[arXiv:2010.05183 [gr-qc]].




\bibitem{Huang:2019arj}
H.~Huang and J.~Yang,
Phys. Rev. D \textbf{100}, no.12, 124063 (2019)
doi:10.1103/PhysRevD.100.124063
[arXiv:1909.04603 [gr-qc]].


\bibitem{Nozawa:2020wet}
M.~Nozawa,
Phys. Rev. D \textbf{103}, no.2, 024004 (2021)
doi:10.1103/PhysRevD.103.024004
[arXiv:2010.07560 [gr-qc]].




\bibitem{Huang:2020qmn}
H.~Huang, H.~L{\"u} and J.~Yang,
Class. Quant. Grav. \textbf{39}, no.18, 185009 (2022)
doi:10.1088/1361-6382/ac8266
[arXiv:2010.00197 [gr-qc]].




\bibitem{Nozawa:2020gzz}
M.~Nozawa,
Phys. Rev. D \textbf{103}, no.2, 024005 (2021)
doi:10.1103/PhysRevD.103.024005
[arXiv:2010.07561 [gr-qc]].

\bibitem{Blazquez-Salcedo:2020nsa}
J.~L.~Bl{\'a}zquez-Salcedo, X.~Y.~Chew, J.~Kunz and D.~H.~Yeom,
Eur. Phys. J. C \textbf{81}, no.9, 858 (2021)
doi:10.1140/epjc/s10052-021-09645-0
[arXiv:2012.06213 [gr-qc]].








\bibitem{Tahamtan:2016fur}
T.~Tahamtan and O.~Svitek,
Phys. Rev. D \textbf{94}, no.6, 064031 (2016)
doi:10.1103/PhysRevD.94.064031
[arXiv:1603.07281 [gr-qc]].


\bibitem{Nozawa:2023boa}
M.~Nozawa and T.~Torii,
Class. Quant. Grav. \textbf{41}, no.6, 065016 (2024)
doi:10.1088/1361-6382/ad26ec
[arXiv:2310.05460 [hep-th]].


\bibitem{Nozawa:2026jls}
M.~Nozawa, T.~Harada and K.~Nakashi,
Phys. Rev. D \textbf{114}, no.12, 124029 (2026)
doi:10.1103/gbzq-6syy
[arXiv:2610.05656 [gr-qc]].





\bibitem{Nozawa:2026wfl}
M.~Nozawa,
Phys. Rev. D \textbf{114}, no.12, 124009 (2026)
doi:10.1103/xs6t-7qf7
[arXiv:2610.34672 [gr-qc]].

\bibitem{Blazquez-Salcedo:2026wbi}
J.~L.~Bl{\'a}zquez-Salcedo, L.~M.~Gonz{\'a}lez-Romero, F.~S.~Khoo, B.~Kleihaus, J.~Kunz and P.~Navarro Moreno,
[arXiv:2610.38659 [gr-qc]].




\bibitem{Dowker:1993bt}
F.~Dowker, J.~P.~Gauntlett, D.~A.~Kastor and J.~H.~Traschen,
Phys. Rev. D \textbf{49}, 2909-2917 (1994)
doi:10.1103/PhysRevD.49.2909
[arXiv:hep-th/9309075 [hep-th]].








\bibitem{Sanchez:2005static}
M.~S\'anchez,
Nonlinear Anal. \textbf{63}, e455-e463 (2005)
doi:10.1016/j.na.2004.09.009
[arXiv:math/0406332 [math.DG]].



\bibitem{Harmark:2003dg}
T.~Harmark and N.~A.~Obers,
Class. Quant. Grav. \textbf{21}, 1709 (2004)
doi:10.1088/0264-9381/21/6/026
[arXiv:hep-th/0309116 [hep-th]].

\bibitem{Elvang:2003mj}
H.~Elvang and R.~Emparan,
JHEP \textbf{11}, 035 (2003)
doi:10.1088/1126-6708/2003/11/035
[arXiv:hep-th/0310008 [hep-th]].

\bibitem{Emparan:2007wm}
R.~Emparan, T.~Harmark, V.~Niarchos, N.~A.~Obers and M.~J.~Rodriguez,
JHEP \textbf{10}, 110 (2007)
doi:10.1088/1126-6708/2007/10/110
[arXiv:0708.2181 [hep-th]].








\bibitem{Hochberg:1997wp}
D.~Hochberg and M.~Visser,
Phys. Rev. D \textbf{56}, 4745-4755 (1997)
doi:10.1103/PhysRevD.56.4745
[arXiv:gr-qc/9704082 [gr-qc]].

\bibitem{Ida:1999an}
D.~Ida and S.~A.~Hayward,
Phys. Lett. A \textbf{260}, 175-181 (1999)
doi:10.1016/S0375-9601(99)00518-6
[arXiv:gr-qc/9905033 [gr-qc]].

\bibitem{Galloway:2011jx}
G.~J.~Galloway,
[arXiv:1101.5549 [math.DG]].


\bibitem{Andersson:2007fh}
L.~Andersson, M.~Mars and W.~Simon,
Adv. Theor. Math. Phys. \textbf{12}, no.4, 853-888 (2008)
doi:10.4310/ATMP.2008.v12.n4.a5
[arXiv:0704.2889 [gr-qc]].




\bibitem{Wang:2022MinMax}
T.~Wang,
``Min-max theory for $G$-invariant minimal hypersurfaces,''
J. Geom. Anal. \textbf{32}, no. 9, 233 (2022)
doi:10.1007/s12220-022-00966-4
[arXiv:2009.10995 [math.DG]].


\bibitem{Ida:2002hg}
D.~Ida and K.~i.~Nakao,
Phys. Rev. D \textbf{66}, 064026 (2002)
doi:10.1103/PhysRevD.66.064026
[arXiv:gr-qc/0204082 [gr-qc]].


\bibitem{Yamada:2009tr}
Y.~Yamada and H.~a.~Shinkai,
Class. Quant. Grav. \textbf{27}, 045012 (2010)
doi:10.1088/0264-9381/27/4/045012
[arXiv:0907.2570 [gr-qc]].
















\bibitem{Maldacena:2026jqd}
J.~Maldacena, A.~Maloney and B.~McPeak,
[arXiv:2605.05336 [hep-th]].



\bibitem{Figueras:2011he}
P.~Figueras, K.~Murata and H.~S.~Reall,
Class. Quant. Grav. \textbf{28}, 225030 (2011)
doi:10.1088/0264-9381/28/22/225030
[arXiv:1107.5785 [gr-qc]].

\bibitem{Gregory:1993vy}
R.~Gregory and R.~Laflamme,
Phys. Rev. Lett. \textbf{70}, 2837-2840 (1993)
doi:10.1103/PhysRevLett.70.2837
[arXiv:hep-th/9301052 [hep-th]].

\bibitem{Figueras:2015hkb}
P.~Figueras, M.~Kunesch and S.~Tunyasuvunakool,
Phys. Rev. Lett. \textbf{116}, no.7, 071102 (2016)
doi:10.1103/PhysRevLett.116.071102
[arXiv:1512.04532 [hep-th]].



\bibitem{Hollands:2010qy}
S.~Hollands, J.~Holland and A.~Ishibashi,
Annales Henri Poincare \textbf{12}, 279-301 (2011)
doi:10.1007/s00023-011-0079-2
[arXiv:1002.0490 [gr-qc]].






\bibitem{Nozawa:2018kfk}
M.~Nozawa, T.~Shiromizu, K.~Izumi and S.~Yamada,
Class. Quant. Grav. \textbf{35}, no.17, 175009 (2018)
doi:10.1088/1361-6382/aad206
[arXiv:1805.11385 [gr-qc]].

\bibitem{Wei:2006}
G.~Wei,
``Manifolds with a lower Ricci curvature bound,''
Surv. Differ. Geom. \textbf{11}, 203-227 (2007)
[arXiv:math/0612107].


\bibitem{Rogatko:2018smj}
M.~Rogatko,
Phys. Rev. D \textbf{97}, no.2, 024001 (2018)
doi:10.1103/PhysRevD.97.024001
[arXiv:1801.01987 [hep-th]].







\bibitem{Emparan:2006mm}
R.~Emparan and H.~S.~Reall,
Class. Quant. Grav. \textbf{23}, R169 (2006)
doi:10.1088/0264-9381/23/20/R01
[arXiv:hep-th/0608012 [hep-th]].


\bibitem{Abreu:2000}
M.~Abreu,
Fields Inst. Commun. \textbf{35} (2003), 1-24
[arXiv:math/0004122 [math.DG]].





\bibitem{Fisher:1948yn}
I.~Z.~Fisher,
Zh. Eksp. Teor. Fiz. \textbf{18}, 636-640 (1948)
[arXiv:gr-qc/9911008 [gr-qc]].



\bibitem{Gibbons:2003yj}
G.~W.~Gibbons,
[arXiv:hep-th/0302199 [hep-th]].






\end{thebibliography}
\end{document}